\documentclass[11pt,letterpaper]{article}
\usepackage[margin=1in]{geometry}
\usepackage{amsmath,amssymb,amsthm,mathtools}
\usepackage{newpxtext,newpxmath}
\usepackage{microtype}
\usepackage{enumitem}
\usepackage{booktabs}
\usepackage{array}
\usepackage{tikz}
\usepackage[framemethod=default]{mdframed}
\usetikzlibrary{arrows.meta,decorations.pathreplacing,positioning,calc}
\definecolor{linkred}{rgb}{0.5,0,0}
\definecolor{citeblue}{rgb}{0,0,0.5}
\usepackage[colorlinks=true,linkcolor=linkred,citecolor=citeblue,urlcolor=citeblue]{hyperref}
\usepackage[capitalise,noabbrev]{cleveref}

\numberwithin{equation}{section}
\theoremstyle{plain}
\newtheorem{theorem}{Theorem}[section]
\newtheorem{lemma}[theorem]{Lemma}
\newtheorem{corollary}[theorem]{Corollary}
\newtheorem{claim}[theorem]{Claim}
\crefname{claim}{Claim}{Claims}
\theoremstyle{definition}

\theoremstyle{remark}
\newtheorem{remark}[theorem]{Remark}

\setlist[enumerate]{label=(\arabic*)}

\makeatletter
\renewcommand*\l@part[2]{%
  \ifnum\c@tocdepth>-2\relax
    \addpenalty\@secpenalty
    \addvspace{2.25em \@plus\p@}%
    \begingroup
      \parindent\z@\centering
      {\large\bfseries #1\par}%
      \nobreak
    \endgroup
    \addvspace{0.5em}%
  \fi}
\makeatother

\newenvironment{algbox}[1]
  {\begin{mdframed}[linewidth=0.6pt,innertopmargin=6pt,innerbottommargin=4pt]
   \noindent #1\par\vspace{4pt}\hrule\vspace{2pt}
   \begin{enumerate}[leftmargin=*,label=\arabic*.]}
  {\end{enumerate}\end{mdframed}}

\newcommand{\E}{\mathop{\mathbb{E}}}
\newcommand{\eps}{\varepsilon}
\newcommand{\R}{\mathbb{R}}

\DeclareMathOperator{\poly}{poly}

\DeclareMathOperator*{\Var}{Var}
\DeclareMathOperator{\Inf}{Inf}
\DeclareMathOperator{\QW}{QW}
\DeclareMathOperator{\dist}{Dist}
\newcommand{\Domain}{\mathsf{Domain}}
\newcommand{\Sim}{\mathrm{Sim}}
\newcommand{\QSim}{\mathrm{QSim}}

\newcommand{\KeyGen}{\mathsf{KeyGen}}
\newcommand{\Enc}{\mathsf{Enc}}
\newcommand{\Dec}{\mathsf{Dec}}
\newcommand{\cA}{\mathcal{A}}
\newcommand{\cB}{\mathcal{B}}
\newcommand{\cC}{\mathcal{C}}
\newcommand{\cD}{\mathcal{D}}
\newcommand{\cV}{\mathcal{V}}
\newcommand{\PKE}{\mathsf{PKE}}
\newcommand{\samp}{\leftarrow}
\newcommand{\zo}{\{0,1\}}

\newcommand{\cS}{\mathcal{S}}

\newcommand{\cX}{\mathcal{X}}
\newcommand{\cZ}{\mathcal{Z}}
\newcommand{\cM}{\mathcal{M}}
\newcommand{\ket}[1]{\lvert #1\rangle}

\newcommand{\ev}[1]{\mathbf{#1}}

\newcommand{\pk}{\mathit{pk}}
\newcommand{\sk}{\mathit{sk}}
\newcommand{\ct}{\mathit{ct}}
\newcommand{\Attack}{\mathrm{Attack}}
\newcommand{\derr}{\mathrm{err}}
\newcommand{\bnd}{\overline{\mathrm{err}}}
\newcommand{\fail}{\mathrm{fail}}

\title{Impossibility of PKE from Quantum Random Oracles\\[0.1em]
\Large{via a Strong Aaronson-Ambainis Simulation Theorem}\par\vspace{0.7em}}

\author{Alper Cakan\\{\small Carnegie Mellon}\and Dakshita Khurana\\{\small UIUC and NTT Research}\and Kabir Tomer\\{\small UIUC}}
\date{}

\begin{document}
\maketitle
\vspace{-0.8em}

\begin{abstract}
We prove that public-key encryption (PKE) with classical keys cannot exist in the
quantum-accessible random oracle model (QROM), even with imperfect correctness, even if all algorithms make quantum queries and ciphertexts are quantum. 
Prior barriers to PKE in the QROM either only applied to restricted settings where certain honest parties make classical queries, or only applied to schemes with {\em perfect correctness},
leaving open the possibility of realizing PKE with (even negligible) correctness errors in the QROM. We rule out this possibility.

To prove this impossibility, we establish a stronger version of the Aaronson-Ambainis (AA) simulation conjecture. The AA conjecture, recently proved by Turturean (2026), implies that the acceptance probability of a $q$-query quantum algorithm can be estimated to within additive error $\varepsilon$ on all but a
$\delta$ fraction of inputs, by a simulator that classically queries $\mathsf{poly}(q,1/\varepsilon,1/\delta)$ bits of the input.

We improve the simulator's query bound to $\mathsf{poly}(q,1/\varepsilon,\log(1/\delta))$ while preserving the same approximation guarantee. 
We obtain this improvement by proving the strong query-weight conjecture of Blanc, Docter, Strassle, and Tan (FOCS 2026), who showed that their conjecture implies this bound.

\end{abstract}

\vfill
\begin{quote}
\small
\setlength{\fboxsep}{8pt}
\noindent\fbox{\parbox{\dimexpr\linewidth-2\fboxsep-2\fboxrule\relax}{%
  \textbf{Use of AI.} This paper was developed with the assistance of ChatGPT. Over a series of interactions with ChatGPT 6-Astra, we reduced the impossibility of public-key encryption with arbitrary decryption error in the QROM to a strong form of the Aaronson--Ambainis simulation conjecture. ChatGPT 6.2-Astra subsequently proved the strong simulation theorem, completing the argument. This paper gives a different, significantly simpler proof of the strong simulation theorem, which was also developed interactively with ChatGPT.
}}
\end{quote}

\newpage
\tableofcontents
\newpage

\section{Introduction}

Can public-key encryption be built from random functions alone? In the random oracle model, all parties, including the adversary, are allowed to query a uniformly random function $H$. Parties are only limited in the number of queries they can make to a random oracle, but all other computation is free. 

Impagliazzo and Rudich~\cite{IR89} and subsequently Barak and Mahmoody~\cite{BM09} showed that in this model, for every key agreement protocol where participants make $O(n)$ classical queries to the random oracle, an adversary with $O(n^2)$ classical queries breaks security of the protocol. As a consequence, public-key encryption cannot be based on the classical black-box use of one-way functions. Does quantum access to the one-way function change the picture? Equivalently,

\begin{center}
{\em Can public-key encryption be built in the quantum random-oracle model (QROM),\\ where honest parties and the adversary can query the random oracle in superposition?}
\end{center}

The answer is no, but only for schemes with classical keys that satisfy {\em perfect correctness}~\cite{LLLL25}, i.e., where decryption does not fail even with inverse exponential probability.
Perfect correctness is a strong requirement, which many natural constructions do not satisfy, leaving open the intriguing possibility of getting around this barrier by building PKE with negligible correctness errors in the QROM. When allowing negligible correctness errors, Kitagawa, Nishimaki, Villanyi, and Yamakawa~\cite{KNVY26} proved an impossibility  in two restricted cases: when key generation makes only classical queries, and when encryption makes only classical queries and the ciphertext is classical. That still left open many interesting pathways to building PKE in the QROM.

This paper addresses the question in its full generality to prove:

\begin{theorem}[Informal version of \cref{thm:pke}]
    For any public-key encryption in the QROM with classical public and secret keys, if honest decryption recovers a uniform bit with probability $1-\gamma$, then a computationally unbounded adversary that sees the public key and one ciphertext recovers the bit with probability at least $1-\gamma-\eps$ by making $\poly(1/\eps)$ queries to the QROM.
\end{theorem}
The key generation, encryption and decryption algorithms of the PKE may all make quantum queries and the ciphertext may be a quantum state. The adversary's queries are polynomial in the lengths of the keys, the output length of the oracle, the numbers of queries of encryption and decryption, and $1/\eps$.

\paragraph{Simulating quantum queries.}
In the classically-accessible random oracle model, the seminal work of  Impagliazzo and Rudich~\cite{IR89} breaks every PKE by querying the random oracle on a small set of inputs that were highly likely to have been queried by the honest protocol.
With quantum access to the random oracle, the honest protocol's queries can access every entry of the random oracle at once, 
so there is no small set of entries that can be learned to break security. 

One way to get around this difficulty is to replace the quantum queries of the
honest algorithms by classical ones, relying on classical simulation of quantum query
algorithms, and then to attack the resulting classical computation. Such simulations
exist: a conjecture of Aaronson and Ambainis~\cite{AA14}, which was recently proved by Turturean~\cite{Tur26}, implies an estimator that classically reads $\poly(q,1/\eps,1/\delta)$
input bits and estimates the acceptance probability of a $q$-query quantum algorithm
within $\eps$, for all but a $\delta$ fraction of inputs.

As we explain in the overview below, to prove a general impossibility for PKE, we must strengthen this statement to drive $\delta$ down at an exponentially faster rate, i.e. we want to make only
$\poly(q, 1/\eps, \log(1/\delta))$ queries. 

Blanc, Docter, Strassle, and Tan~\cite{BDST26} asked whether such a simulation exists, and they proved that it does when the queries are made in a constant number of rounds~\cite[Theorem~1]{BDST26}. Moreover, they showed that it follows from a {\em strong query-weight} conjecture about how quantum algorithms distribute their queries~\cite[Conjecture~2 and Remark~2.1]{BDST26}. We prove this conjecture for any number of rounds (\cref{lem:heavy,rem:bdst}). Together with their work, this gives the following theorem, for which we also give a self-contained proof with explicit bounds (\cref{thm:main}). Our proof uses their simulator, and it bounds the number of queries with a different argument.

\begin{theorem}[Informal version of \cref{thm:main}]
   Let $\eps,\delta\in(0,1/2)$. For every quantum algorithm that makes $q$ queries to an input, there is a deterministic classical algorithm that makes
$\poly(q,1/\eps,\log(1/\delta))$ queries to the input and estimates the
acceptance probability of the quantum algorithm within $\eps$, for all but a
$\delta$ fraction of inputs. 
\end{theorem}

\paragraph{Applications to complexity theory.}
Since its failure probability can be exponentially small, strong simulation survives a union bound over all inputs of a given length. As a result, we obtain the following consequences for complexity classes relative to a random oracle (\cref{sec:complexity}).

\begin{theorem}[Informal version of \cref{thm:decision}]\label{thm:inf-decision}
Let $H$ be a random oracle, and let $O$ be any oracle. Then $\mathsf{PromiseP}^{H,O}=\mathsf{PromiseBQP}^{H,O}$ holds with probability $1$ if $\mathsf{PromiseBPP}^O=\mathsf{PromiseBQP}^O$, and with probability $0$ otherwise.
\end{theorem}

This statement was already established by~\cite{BDST26} assuming their strong-query weight conjecture, which we prove.
For $O=\emptyset$, \cref{thm:inf-decision} shows that $\mathsf{PromiseBPP}\neq\mathsf{PromiseBQP}$ relative to a random oracle if and only if $\mathsf{PromiseBPP}\neq\mathsf{PromiseBQP}$. Previously, combining the work of Blanc et al.~\cite{BDST26} with the proof of the Aaronson--Ambainis conjecture~\cite{Tur26} only showed that if $\mathsf{PromiseBPP}=\mathsf{PromiseBQP}$, then $\mathsf{PromiseBQP}^H\subseteq\mathsf{PromiseHeurBPP}^H$ with probability $1$~\cite[Theorem~11]{BDST26}. That is, every quantum algorithm then has a classical simulation that errs on an inverse-polynomial fraction of the inputs of each length.

\begin{theorem}[Informal version of \cref{thm:search}]\label{thm:inf-search}
Let $H$ be a random oracle, and let $O$ be an oracle with $\mathsf{PromiseBPP}^O=\mathsf{PromiseBQP}^O$. Then $\mathsf{TFNP}^{H,O}\cap\mathsf{FBQP}^{H,O}\not\subseteq\mathsf{FBPP}^{H,O}$ with probability $1$.
\end{theorem}

For a $\mathsf{PSPACE}$-complete $O$, the hypothesis of \cref{thm:inf-search} holds unconditionally. Thus, \cref{thm:inf-decision,thm:inf-search} give oracles relative to which $\mathsf{PromiseP}=\mathsf{PromiseBQP}$, and yet quantum algorithms solve a search problem that classical algorithms cannot solve, even though its solutions can be verified classically~\cite{YZ24}. An oracle relative to which $\mathsf{P}=\mathsf{BQP}$ and $\mathsf{TFNP}\cap\mathsf{FBQP}\not\subseteq\mathsf{FBPP}$ follows easily by combining the oracle of Fortnow and Rogers~\cite{FR99} with the search problem of Yamakawa and Zhandry~\cite{YZ24}. Our result is stronger and arguably more natural, since it collapses $\mathsf{PromiseBQP}$, and not only $\mathsf{BQP}$, to deterministic polynomial time.

\begin{theorem}[Informal version of \cref{thm:witness}]\label{thm:inf-witness}
Let $H$ be a random oracle, and let $O$ be an oracle with $\mathsf{PromiseBPP}^O=\mathsf{PromiseBQP}^O$. Then, with probability $1$, each level of $\mathsf{QCPH}^{H,O}$ equals the corresponding level of $\mathsf{PH}^{H,O}$. In particular, $\mathsf{QCMA}^{H,O}=\mathsf{NP}^{H,O}$.
\end{theorem}

Our result thus shows that quantum verifiers offer no advantage over classical verifiers for classical witnesses, at any level of the quantum-classical polynomial hierarchy $\mathsf{QCPH}$~\cite{GSSSY18}. Recently, \c{C}akan~\cite{Cak26} obtained a similar result for oracles drawn from any distribution with a property called contractive simultaneous incompressibility, which includes highly biased random oracles, but not fair coin random oracles.

\paragraph{Oracle-dependent classical advice.}
A classical simulator can estimate a quantum algorithm's acceptance probability even when the algorithm receives an $m$-bit classical advice string chosen after seeing the entire random oracle $H$ (\cref{sec:advice}). Given the same advice, the simulator uses polynomially many classical queries and, for all but a $\delta$ fraction of oracles, its estimate is within $\eps$ for every advice string simultaneously. This follows by applying our simulation theorem with failure probability $\delta/2^m$ for each fixed string and taking a union bound over all $2^m$ strings, which introduces only polynomial dependence on $m$ in the query bound.
\section{Technical Overview}\label{sec:overview}

In this section, we give an informal technical overview of the proofs. We start by explaining why the impossibility of public-key encryption in the QROM calls for a strong simulation of quantum queries, and then we give a map of the rest of the overview.

\subsection{The Need for Strong Simulation}\label{sec:overview-need}

Recall that our goal is to break every public-key encryption scheme $(\KeyGen,\Enc,\Dec)$ in the QROM, where the scheme has classical keys of length $\ell$, all of its algorithms can make quantum queries to the random oracle $H$, and decryption is allowed to fail with some probability. We now discuss why the existing approaches do not achieve this.

\paragraph{Learning the queries of the honest algorithms.}
The classical attacks of Impagliazzo and Rudich~\cite{IR89} and of Barak and Mahmoody~\cite{BM09} query the oracle on all the inputs that the honest algorithms are likely to have queried. After learning these inputs, the adversary can make up an execution of the honest algorithms that agrees with everything it has seen, and this execution turns out to be as good as the real one. However, this approach inherently relies on classical queries: an algorithm that makes even a single quantum query can query all the inputs in superposition, and thus there is no small set of inputs to learn.

\paragraph{Relying on perfect correctness.}
Li, Li, Li, and Liu~\cite{LLLL25} break every scheme with classical keys in the QROM, but only when the scheme is perfectly correct. Perfect correctness makes the task of the adversary much easier, since it is a guarantee about \emph{every} execution of the scheme: roughly speaking, the adversary only needs to find \emph{some} secret key that is consistent with the public key, and it does not need to know how well this key decrypts. Once decryption is allowed to fail, even with a negligible probability, correctness is only a guarantee about a \emph{random} execution, and a key that is merely consistent with the public key can be one of the rare keys that decrypt badly (we discuss this in more detail in \cref{sec:overview-pke}). For schemes with correctness errors, Kitagawa, Nishimaki, Villanyi, and Yamakawa~\cite{KNVY26} obtain an impossibility only in two restricted cases, namely when $\KeyGen$ makes only classical queries, and when $\Enc$ makes only classical queries and the ciphertext is classical.

\paragraph{Simulating the quantum queries.}
A natural approach to handle correctness errors is to have the adversary \emph{estimate} how well each candidate secret key decrypts with the real oracle, and then decrypt with the best one. Decryption is a quantum algorithm, but we can try to replace its quantum queries with classical ones. Indeed, a conjecture of Aaronson and Ambainis~\cite{AA14}, which was recently proved by Turturean~\cite{Tur26}, implies the following simulation: for any quantum algorithm that makes $q$ queries to its input, there is a classical algorithm that makes $\poly(q,1/\eps,1/\delta)$ queries and estimates the acceptance probability of the quantum algorithm within $\eps$, for all but a $\delta$ fraction of the inputs.

Unfortunately, this simulation is not sufficient. The issue is the following. For each candidate key, the simulation is wrong on a $\delta$ fraction of \emph{bad} oracles. However, the keys of the scheme depend on the oracle: $\KeyGen$, which sees $H$, might output exactly a key for which $H$ is bad. Since there are $2^{O(\ell)}$ possible keys, the natural way to rule this out is a union bound over all of them, which requires
\[
  \delta\ll2^{-O(\ell)}.
\]
However, the simulation above then makes $\poly(1/\delta)=2^{\Omega(\ell)}$ queries, whereas we want an adversary that makes polynomially many queries.

\paragraph{Strong simulation.}
Thus, what we need is a simulation whose number of queries depends only \emph{polylogarithmically} on $1/\delta$. We call this a \emph{strong simulation}, and our main technical result is the following.

\begin{quote}
\textbf{Strong Simulation Theorem (\cref{thm:main}, informal).} For every quantum algorithm $\cA$ that makes $q$ queries to an input $x\in\{0,1\}^N$ and every $\eps,\delta\in(0,1/2)$, there is a deterministic classical algorithm that makes $\poly(q,1/\eps,\log(1/\delta))$ queries to $x$ and outputs a value within $\eps$ of the acceptance probability of $\cA$ on $x$, for all but a $\delta$ fraction of the inputs $x$.
\end{quote}

Blanc, Docter, Strassle, and Tan~\cite{BDST26} asked whether such a simulation exists, and they proved it for algorithms that make their queries in a constant number of rounds. They also showed that it follows from a conjecture about query weights, which we describe in \cref{sec:overview-sim}. We prove this conjecture, and hence strong simulation, for all quantum query algorithms. Note that for $\delta=2^{-O(\ell)}$, our simulation makes only $\poly(q,1/\eps,\ell)$ queries, and this is what makes our attack on public-key encryption possible.

\paragraph{Organization of the overview.}
The rest of this overview is organized as follows. In \cref{sec:overview-sim}, we recall the known approaches to simulation, and we explain how strong simulation follows from a concentration bound for quantum query algorithms, which we call the Exponential Heavy-Variable Lemma. In \cref{sec:overview-heavy}, we explain how we prove this lemma, which is the main technical part of our work. Finally, in \cref{sec:overview-pke}, we explain how strong simulation shows the impossibility of public-key encryption.

\subsection{Strong Simulation from the Exponential Heavy-Variable Lemma}\label{sec:overview-sim}

We now explain how we obtain strong simulation. Throughout, $\cA$ is a quantum algorithm that makes at most $q$ queries to an input $x\in\{0,1\}^N$, and we will write $f_{\cA}(x)=\Pr[\cA^x=1]$ to denote its acceptance probability. Recall that our goal is to construct a deterministic classical algorithm that makes $\poly(q,1/\eps,\log(1/\delta))$ queries to $x$ and outputs a value within $\eps$ of $f_{\cA}(x)$, for all but a $\delta$ fraction of the inputs.

We start with the two known approaches to simulation, both of which make $\poly(1/\delta)$ queries. They follow the same template, in which the simulator repeatedly queries an address that is ``important'' for $\cA$, and once no important address remains, it outputs the average of $f_{\cA}$ over the inputs that agree with the answers that it has received. The two approaches differ in what important means. In the first approach, it means that $f_{\cA}$ depends strongly on the bit at this address, and in the second, it means that $\cA$ queries this address heavily.

\paragraph{Approach 1: Influences~\cite{AA14}.}
The first approach is due to Aaronson and Ambainis~\cite{AA14}. By the polynomial method, $f_{\cA}$ is a polynomial of degree at most $2q$ with values in $[0,1]$. We will write
\[
  \Inf_i(f_{\cA})=\E_x\big[(f_{\cA}(x)-f_{\cA}(x^{\oplus i}))^2\big]
\]
to denote the \emph{influence} of bit $i$, that is, the expected squared change of $f_{\cA}$ when we flip bit $i$. The conjecture of Aaronson and Ambainis, which is now a theorem~\cite{Tur26}, says that every such polynomial with variance $v$ has a bit with influence at least $\poly(v/q)$. This gives the following simulator. As long as the variance of $f_{\cA}$ over the inputs that agree with the answers so far is more than $\eps^2\delta/2$, the simulator queries the address of a bit with the largest influence. Once the variance is small, by Chebyshev's inequality, the average of $f_{\cA}$ over these inputs is within $\eps$ of $f_{\cA}(x)$ except with probability $\delta/2$.

To bound the number of queries, observe that each query removes the influence of the bit at the queried address, which is at least $\poly(\eps^2\delta/q)$, from the total influence, while the other influences do not change on average over the answer. Since the total influence is at most $2q$ at the beginning, the simulator stops after $\poly(q,1/\eps,1/\delta)$ queries in expectation. Note that the factor $1/\delta$ is unavoidable in this approach, since an event of probability $\delta$ contributes only about $\delta$ to the variance, and thus the progress that each query is guaranteed to make is only $\poly(\delta)$.

\paragraph{Approach 2: Query weights~\cite{BDST26}.}
The second approach is due to Blanc, Docter, Strassle, and Tan~\cite{BDST26}. We will write $\QW_{\cA,i}(x)$ to denote the \emph{query weight} of $\cA$ on address $i$, which measures how much $\cA$ queries this address. Namely, it is the sum, over the queries of $\cA$ on the input $x$, of the probability of seeing the address $i$ if we measured the query register just before that query. By the hybrid argument~\cite{BBBV97}, flipping bit $i$ changes $f_{\cA}(x)$ by at most $2\sqrt{q\cdot\QW_{\cA,i}(x)}$, and thus
\[
  \Inf_i(f_{\cA})\le4q\cdot\E_x[\QW_{\cA,i}(x)].
\]
In other words, if the bit at an address has large influence, then this address also has large expected query weight. However, the converse does not hold, since the query weights describe how $\cA$ distributes its at most $q$ queries among the addresses, and they can be much larger than the influences. Blanc et al.\ simulate $\cA$ by querying the addresses with large expected query weight, and they show that this works assuming their \emph{heavy-variable conjecture}, which states that if $f_{\cA}(x)\ge2/3$ and $f_{\cA}(x)\le1/3$ each hold with probability at least $\delta$ (over random choice of $x$), then some address has expected query weight at least $\poly(\delta/q)$. Since the influence of each bit is at most $4q$ times the expected query weight on its address, the AA theorem implies this conjecture, and thus this approach also makes $\poly(q,1/\eps,1/\delta)$ queries.

\paragraph{Which approach can be strengthened?}
To make the number of queries polynomial in $\log(1/\delta)$, we would like to replace the bound $\poly(\delta/q)$ in the statements above with $\poly(1/(q\log(1/\delta)))$. For influences, this is impossible. To see this, consider the AND of $d$ bits, which is a polynomial of degree $d$ that equals $1$ with probability $\delta=2^{-d}$ and $0$ otherwise. Thus every bit has influence only $2^{1-d}=2\delta$, which is exponentially small in $d$. Yet, AND can be simulated in exactly $q=d$ queries. Plugging in $q=d$ and $\delta=2^{-d}$, the strengthened claim would say that some bit has to have influence at least $1/{\poly(d)}$, which is false.
Thus, it appears that influences are not the ``right'' metric to use to prove the stronger simulation theorem\footnote{One could consider an approach that instead looks at {\em shares of influence}, which is the influence of a single bit divided by the total influence of all bits. GPT-6.2 confirms that such an approach can be made to work. But the approach we discuss next turns out to be simpler.}.

The query weights approach turns out to be more amenable to such a strengthening.
Intuitively, the difference between the two approaches is the difference between depending on a bit and querying its address. Indeed, when an event is rare, the dependence on every bit is small, but an algorithm must still query the addresses of the bits that decide the event. Therefore, to obtain strong simulation, we need to go through query weights.

For query weights, Blanc et al.\ in fact proposed the following strengthened bound, with dependence on $1/\log(1/\delta)$ instead of $\delta$.

\begin{quote}
\textbf{Exponential Heavy-Variable Conjecture (\cite[Conjecture~2]{BDST26}).}
Let $\cA$ be a $q$-query quantum algorithm and let $x$ be uniform on $\{0,1\}^N$. Suppose that $f_{\cA}(x)\ge 2/3$ and $f_{\cA}(x)\le 1/3$ each hold with probability at least $\delta>0$. Then there is an address $i\in[N]$ with expected query weight $\E_x[\QW_{\cA,i}(x)]\ge 1/\poly(q\log(1/\delta))$.
\end{quote}

They showed that this conjecture implies strong simulation~\cite[Remark~2.1]{BDST26}, and they proved it for algorithms that make a constant number of rounds of queries. We prove their conjecture for all algorithms, and this gives strong simulation.

To prove the  conjecture, suppose instead that every address has small expected query weight. Then it suffices to show that $f_{\cA}(x)$ is within $1/6$ of its mean on all but a $\delta/2$ fraction of inputs. Indeed, if the mean is at most $1/2$, this rules out a high-acceptance set of density $\delta$, and if the mean is above $1/2$, it rules out a low-acceptance set of density $\delta$. The following lemma gives this concentration bound for any accuracy $\varepsilon$.

\begin{lemma}
[Informal version of  \cref{lem:heavy}]
\label{lem:infexp}
There is a threshold $h=\poly(\eps/(q\log(1/\delta)))$ such that if $\E_x[\QW_{\cA,i}(x)]\le h$ for every $i\in[N]$, then $|f_{\cA}(x)-\E_x[f_{\cA}(x)]|<\eps$ with probability at least $1-\delta$ over a uniformly random $x\in\{0,1\}^N$.
\end{lemma}

The main difficulty in proving this lemma is that $\cA$ may adapt its queries to the input. Indeed, for a nonadaptive $\cA$, whose query weights do not depend on $x$, standard concentration inequalities suffice~\cite{BDST26}. We give an overview of the proof of the lemma in \cref{sec:overview-heavy}, and in the rest of this section, we explain how it gives strong simulation. Since the lemma implies the conjecture, the work of Blanc et al.~\cite[Remark~2.1]{BDST26} already turns it into a classical simulator that makes $\poly(q,1/\eps,\log(1/\delta))$ queries. We describe their simulator below to keep the exposition self-contained, and we bound its number of queries with a different argument.

\paragraph{The simulator.}
At a high level, the classical simulator queries every address that $\cA$ is likely to query, and then it outputs the average acceptance probability of $\cA$ over the remaining bits, which is accurate by the lemma. 

In more detail, the simulator maintains a \emph{database} $D$ of the answers that it has received so far. We will write $\Domain(D)$ to denote the set of addresses in $D$, and $U(D)$ to denote the uniform distribution over the inputs that agree with $D$. We will also write $a_{\cA,i}(D)$ to denote the expected query weight of $\cA$ on address $i$, and $\mu_{\cA}(D)$ to denote the expected acceptance probability of $\cA$, both over an input sampled randomly from $U(D)$.

The simulator works as follows.
\begin{enumerate}
  \item Set $D=\emptyset$.
  \item As long as some address $i\notin\Domain(D)$ satisfies $a_{\cA,i}(D)>h$, query $x_i$ for such an address $i$, and add the answer to $D$.
  \item Output $\mu_{\cA}(D)$.
\end{enumerate}

We first argue that the output is accurate. Observe that when the simulator reaches the last step, conditioned on the answers that it has seen, the input has distribution $U(D)$, and thus its bits at the addresses outside $\Domain(D)$ are independent and uniform. Moreover, every remaining address has expected query weight at most $h$. Hence, we can apply the lemma to $\cA$ with the bits in $D$ fixed, and it shows that the output $\mu_{\cA}(D)$ is within $\eps$ of $f_{\cA}(x)$ except with probability $\delta$.

We now bound the number of queries. To this end, we consider the potential
\[
  \Phi_{\cA}(D)=\sum_{i\notin\Domain(D)}a_{\cA,i}(D),
\]
which is always in $[0,q]$, since $\cA$ makes at most $q$ queries. Observe that each query of the simulator decreases this potential by more than $h$ in expectation. Indeed, when the simulator queries address $i$, its weight, which is more than $h$, is subtracted from the sum, while the contributions from other terms do not change on average over the answer. Thus, from any database $D$, the simulator makes at most $q/h$ further queries in expectation. By Markov's inequality, it stops within $2q/h$ further queries with probability at least $1/2$.  This bound holds when starting from every database, so whenever the simulator starts a new block of $\lceil 2q/h\rceil$ queries, its conditional probability of needing another block is at most $1/2$. Thus the simulator needs more than $k$ blocks with probability at most $2^{-k}$. Taking $k=\lceil\log_2(1/\delta)\rceil$, we conclude that
\[
  O\big((q/h)\cdot\log(1/\delta)\big)=\poly(q,1/\eps,\log(1/\delta))
\]
queries suffice except with probability $\delta$.\footnote{Blanc et al.\ instead bound the number of queries with the Azuma--Hoeffding inequality.}

\paragraph{Quantum implementation.}
The classical simulator above computes $a_{\cA,i}(D)$ and $\mu_{\cA}(D)$ exactly, which may take time exponential in $N$. These values can also be {\em efficiently} estimated in quantum polynomial time\footnote{This is not needed for our PKE impossibility, but has other applications that we discuss later.}. To do this, run $\cA$ on $O(q)$-wise independent inputs that agree with $D$. Note that such inputs give the same values as uniformly random ones, since these values are expectations of polynomials of degree $O(q)$~\cite{BBCMW01}.

By measuring the query register at different steps across multiple such runs, a simulator can sample the addresses $\cA$ queries, and use these samples to estimate the query weight at the heavily queried addresses. It then queries an address whose estimated expected query weight is large. By Chernoff bounds and a union bound over the $N$ addresses, $\poly(q,1/\eps,\log(1/\delta))\cdot\log N$ runs in each step suffice to guarantee that every queried address has expected query weight $\Omega(h)$, and that the simulator stops only when all the expected query weights are at most $h$. As a result, both the bound on the number of queries and the accuracy guarantee are preserved for the resulting efficient simulator.
\subsection{Proving the Exponential Heavy-Variable Conjecture}\label{sec:overview-heavy}
We now give an overview of how the Exponential Heavy-Variable Conjecture is proved. We first recall how Blanc et al.~\cite{BDST26} prove the special case for algorithms that have constant query depth $d = O(1)$.

As before, $\cA$ denotes the quantum query algorithm, and for any fixed input $x$, $\QW_{\cA,i}(x)$ measures the total weight of $\cA$ on index $i$, summed over all its queries. 
We denote by $a_i$ the average of this number over uniformly random $x$, that is, $a_i = \E_x[\QW_{\cA,i}(x)]$.

We denote by $\QW_{\cA}(x)$ the concatenation $(\QW_{\cA,1}(x),\dots,\QW_{\cA,N}(x))$, and by $a$ the concatenation $(a_1,\dots,a_N)$.

\paragraph{Query Depth $d=1$.}
Blanc et al.\ start with the case of query depth $d = 1$, that is, the algorithm makes all its queries in parallel. Since the algorithm is nonadaptive, its query weights do not depend on the input, so $\QW_{\cA,i}(x)=a_i$ for every input $x$. 

For $b\in\{0,1\}$, let $B_b$ be the set of inputs on which $\cA$ outputs $b$ with probability at least $2/3$, that is, $B_0=\{x: f_{\cA}(x)\le1/3\}$ and $B_1=\{x: f_{\cA}(x)\ge2/3\}$. We want to show that if every $a_i$ is at most a threshold $h=1/(\poly(q)\cdot\log(1/\delta))$, then $B_0$ and $B_1$ cannot both have probability more than $\delta$.

For a weight vector $w\in[0,\infty)^N$, we define \emph{$w$-distance} as
\[
  \dist_w(x,y)=\sum_{i:\,x_i\ne y_i}w_i\qquad\text{and}\qquad\dist_w(x,B)=\min_{y\in B}\dist_w(x,y).
\]
By the hybrid argument~\cite{BBBV97}, $|f_{\cA}(y)-f_{\cA}(z)|\le2\sqrt{q\cdot\dist_a(y,z)}$ for all inputs $y$ and $z$, so every input in $B_0$ has $a$-distance $\Omega(1/q)$ from every input in $B_1$. Hence, by the triangle inequality, $\dist_a(x,B_0)+\dist_a(x,B_1)=\Omega(1/q)$ for every input $x$. Taking the expectation over $x$, we get that at least one of $\E_x[\dist_a(x,B_0)]$ and $\E_x[\dist_a(x,B_1)]$ is $\Omega(1/q)$. Suppose that $\E_x[\dist_a(x,B_1)]=\Omega(1/q)$. One can show that then $\Pr[B_1]<\delta$, as follows. 

Write $g(x)=\dist_a(x,B_1)$. Flipping bit $i$ of $x$ changes $g(x)$ by at most $a_i$. Since $g(x)=0$ for every $x\in B_1$, applying McDiarmid's inequality\footnote{McDiarmid's inequality~\cite{McD89} (\cref{lem:mcdiarmid}) states that if $X$ is uniform on $\{0,1\}^n$ and flipping bit $i$ changes a real-valued function $F$ by at most $c_i$, then for every $u>0$, $\Pr[F(X)\le \E[F(X)]-u]\le \exp(-2u^2/\sum_i c_i^2)$. The same bound holds for $\Pr[F(X)\ge \E[F(X)]+u]$.} with $u=\E_x[g(x)]$ gives
\[
  \Pr[B_1]\le\Pr_x[g(x)=0]\le\exp\Big(-\frac{2\,\E_x[g(x)]^2}{\|a\|_2^2}\Big)\le\exp\big(-\Omega(1/(q^2\|a\|_2^2))\big).
\]
In other words, a set has small probability if the expected $a$-distance from a uniformly random input to the set is large compared to $\|a\|_2$. Finally, by Hölder's inequality, $\|a\|_2^2\le\|a\|_\infty\cdot\|a\|_1\le q\cdot\|a\|_\infty$. Hence, if every $a_i$ is at most $h$, then $\Pr[B_1]\le\exp(-\Omega(1/(q^3h)))$, which is less than $\delta$ for a suitable $h=1/(\poly(q)\cdot\log(1/\delta))$.

\paragraph{Adaptive algorithms with $d = O(1)$.}
In this case, the hybrid argument~\cite{BBBV97} still shows that every $x\in B_0$ has $\dist_{\QW_{\cA}(x)}(x,B_1)=\Omega(1/q)$. In the nonadaptive case, address $i$ had the same weight $a_i = \QW_{A, i}(x)$ on every $x$, so $a_i$ was independent of $x$. For an adaptive algorithm, changing one bit of $x$ can change where $\cA$ queries next, and hence the weights on other addresses as well. As a result, changing a single bit of $x$ can change $g(x) = \dist_{\QW_{\cA}(x)}(x,B_1)$ by a large amount, and McDiarmid's inequality no longer gives a useful bound. Instead, Blanc et al.\ use Talagrand's convex-distance inequality, which allows weights that depend on the input. Formally, the \emph{convex distance} from an input $x$ to a set $B$ of inputs is
\[
  d_T(x,B)=\sup_\alpha\dist_\alpha(x,B),
\]
where the supremum is over all weight vectors $\alpha\in[0,\infty)^N$ with $\|\alpha\|_2\le1$. Talagrand's inequality~\cite{Tal95} (\cref{thm:tal}) states that
\[
  \E_x\big[e^{d_T(x,B)^2/4}\big]\le1/\Pr[B].
\]
By Jensen's inequality, this implies $\Pr[B]\le\exp(-\E_x[d_T(x,B)^2]/4)$. Thus, just like the bound from McDiarmid's inequality, it shows that $B$ has small probability if the expected squared convex distance from a uniformly random input to $B$ is large. Moreover, by Markov's inequality, $\Pr[B]\cdot\Pr[d_T(x,B)\ge s]\le e^{-s^2/4}$ for every $s>0$.

They use this bound for the set $B_1$. To this end, they show that there is a single value $s$ such that $d_T(x,B_1)\ge s$ for every $x\in B_0$ whose query weights are small. Specifically, suppose that the largest query weight $\|{\QW}_{\cA}(x)\|_\infty$ is at most a threshold $\gamma>0$. Then $\|{\QW}_{\cA}(x)\|_2^2\le\|{\QW}_{\cA}(x)\|_\infty\cdot\|{\QW}_{\cA}(x)\|_1\le q\gamma$, so $\alpha=\QW_{\cA}(x)/\sqrt{q\gamma}$ has $\|\alpha\|_2\le1$.\footnote{The normalization $\sqrt{q\gamma}$ does not depend on $x$, and this is why $s$ does not depend on $x$ either. Normalizing by $\|{\QW}_{\cA}(x)\|_2$ instead would give a bound that depends on $x$ and is only $\Omega(1/q^2)$ in the worst case.} Hence, by the definition of $d_T$ and the hybrid argument,
\[
  d_T(x,B_1)\ge\dist_{\QW_{\cA}(x)}(x,B_1)/\sqrt{q\gamma}\ge s,\qquad\text{where }s=\Omega\big(1/(q\sqrt{q\gamma})\big).
\]
Consequently, every $x\in B_0$ satisfies $d_T(x,B_1)\ge s$ or $\|{\QW}_{\cA}(x)\|_\infty>\gamma$, and thus
\[
  \Pr[B_0]\le\Pr[d_T(x,B_1)\ge s]+\Pr\big[\|{\QW}_{\cA}(x)\|_\infty>\gamma\big].
\]
Finally, multiplying both sides by $\Pr[B_1]\le1$, and bounding the first term by Talagrand's inequality, we obtain
\[
  \Pr[B_0]\cdot\Pr[B_1]\le e^{-\Omega(1/(q^3\gamma))}+\Pr\big[\|{\QW}_{\cA}(x)\|_\infty>\gamma\big].
\]
For $\gamma=1/(\poly(q)\cdot\log(1/\delta))$, the first term is at most $\delta^2/2$. Hence, if the largest query weight exceeds $\gamma$ with probability at most $\delta^2/2$, then $\Pr[B_0]\cdot\Pr[B_1]\le\delta^2$, and $B_0$ and $B_1$ cannot both have probability more than $\delta$.

\paragraph{Bounding the largest query weight.}
They bound the probability that the largest query weight exceeds $\gamma$ by induction on the rounds of $\cA$. 

For the base case, the query weights in the first round do not depend on $x$, so each of them equals its expectation, which is at most $h$. 

For the inductive step, let $r\ge2$. Then the query weight of $\cA$ on address $i$ in round $r$ is the acceptance probability of the algorithm that runs the first $r-1$ rounds of $\cA$, measures the query register of round $r$, and accepts if the outcome is $i$. Hence, a variant of the argument above, applied to this algorithm, shows the following. If the query weights in the first $r-1$ rounds are at most a threshold $\gamma_{r-1}$ except with small probability, and $\gamma_{r-1}\ll\gamma_r^2$, then this query weight exceeds a threshold $\gamma_r$ with probability at most $\delta^2/(2dN)$. Finally, a union bound over the $N$ addresses and the $d$ rounds shows that the largest query weight is at most $\gamma=\gamma_d$ except with probability $\delta^2/2$. However, since $h\le\gamma_1$ and $\gamma_{r-1}\ll\gamma_r^2$ for every $r$, the threshold $h$ must be doubly exponentially small in $d$.\footnote{They improve this to singly exponential by bounding, instead of the largest query weight, the probability that the set of addresses queried in a round intersects a fixed small set of addresses. A similar square-root loss between consecutive rounds appears in the analysis of certified randomness against shallow-query adversaries by Khurana, Roberts, and Tal~\cite{KRT26}.} The induction is needed because the hybrid argument bounds the distance from $B_1$ only for the inputs in $B_0$, which may have probability only $\delta$. Hence, the argument requires $d_T(x,B_1)\ge s$ on all of $B_0$ except a set of probability much smaller than $\delta$, and thus a bound on the largest query weight that fails only with such a small probability.

\paragraph{Our proof.}
We now describe the full proof of the conjecture, which avoids the above induction over rounds. 

Recall that for nonadaptive algorithms, the triangle inequality gave a lower bound on the expected distance from a uniformly random input to $B_0$ or to $B_1$, and McDiarmid's inequality needed only this expectation. The goal is to obtain such a lower bound for {\em every algorithm} (instead of only nonadaptive algorithms). This is done by considering the distance to the set of inputs on which $f_{\cA}$ exceeds its mean by $\eps$, instead of the distance between $B_0$ and $B_1$. As a result (as we will explain below), it suffices to bound the Euclidean norm of the query weights in expectation, instead of on almost all inputs. Moreover, this directly gives the concentration bound of \cref{lem:infexp}, instead of only showing that $B_0$ and $B_1$ cannot both have large probability. This concentration bound says that when every address has expected query weight at most a threshold $h=\mathsf{poly}(\eps/(q\log(1/\delta)))$, the acceptance probability $f_{\cA}(x)$ differs from its mean by less than $\eps$ on all but a $\delta$ fraction of inputs.

Specifically, let $\cA$ be an arbitrary algorithm whose expected query weights $\E_x[\QW_{\cA,i}(x)]$ are all at most $h$, and let $\mu_{\cA}=\E_x[f_{\cA}(x)]$. Since the lower tail follows by negating the output of $\cA$, it suffices to show that the set $\ev{BAD}=\{x:\ f_{\cA}(x)\ge\mu_{\cA}+\eps\}$ has probability $p\le\delta/2$. The hybrid argument gives a lower bound on the expected distance from a random input to $\ev{BAD}$. We will show that if $\ev{BAD}$ had probability greater than $\delta/2$, the expected distance would be smaller than this lower bound.

For the lower bound, the hybrid argument gives $\dist(x)=\dist_{\QW_{\cA}(x)}(x,\ev{BAD})\ge\max(0,\mu_{\cA}+\eps-f_{\cA}(x))^2/(4q)$ for every input $x$. Since $\E_x[\mu_{\cA}+\eps-f_{\cA}(x)]=\eps$, Jensen's inequality then gives
\[
  \E_x[\dist(x)]\ge\frac{\eps^2}{4q}.
\]
Now suppose that $\Pr[\ev{BAD}]>\delta/2$. We will show that $\E_x[\dist(x)]<\frac{\eps^2}{4q}$, contradicting the lower bound derived above. 

To use the assumption that $\ev{BAD}$ has large probability, we return to Talagrand's distance $d_T(x,\ev{BAD})$. Recall how this distance is defined. Give the coordinates nonnegative weights whose squares sum to one. For these weights, the distance from $x$ to $\ev{BAD}$ is the minimum total weight of the bits one must flip to reach an input in $\ev{BAD}$. Then $d_T(x,\ev{BAD})$ is the largest such distance over all choices of weights.

Talagrand's inequality gives $\E_x[d_T(x,\ev{BAD})^2]\le4\log(1/p)$, where $p=\Pr[\ev{BAD}]$. To connect this to our distance $\dist(x)$, take the query weights at $x$ and divide them by their Euclidean norm. These are among the weights allowed in the definition of $d_T$, so
\[
  \dist(x)\le\|{\QW}_{\cA}(x)\|_2\cdot d_T(x,\ev{BAD}).
\]
Both factors $\|{\QW}_{\cA}(x)\|_2$  and 
$d_T(x,\ev{BAD})$
depend on the same $x$. 
They could be large on the same inputs, so averaging their product is different from multiplying their averages.
Nevertheless, since we only need the expectation of $\dist(x)$, the Cauchy--Schwarz inequality lets us bound the expected product by separating out the factors:
\[
  \begin{aligned}
    \E_x[\dist(x)]
      &\le \E_x[\|{\QW}_{\cA}(x)\|_2\cdot d_T(x,\ev{BAD})] \\
      &\le \sqrt{\E_x\big[\|{\QW}_{\cA}(x)\|_2^2\big]\cdot\E_x\big[d_T(x,\ev{BAD})^2\big]} \\
      &\le 2\sqrt{\E_x\big[\|{\QW}_{\cA}(x)\|_2^2\big]\cdot\log(1/p)}.
  \end{aligned}
\]
Recall that we are assuming $p>\delta/2$, so $\log(1/p)<\log(2/\delta)$. By the upper bound we just proved, it therefore suffices to show that
\[
  \E_x\big[\|{\QW}_{\cA}(x)\|_2^2\big]\le\frac{\eps^4}{64q^2\log(2/\delta)}.
\]
Indeed, substituting this estimate into the upper bound gives $\E_x[\dist(x)]<\eps^2/(4q)$, contradicting the hybrid lower bound. It remains to prove this bound on the \emph{second moment} of the query weights.

For a nonadaptive $\cA$, the second moment equals $\|a\|_2^2$, which is at most $qh$ by Hölder's inequality. In general, the second moment also includes the variances of the query weights, since
\[
  \E_x\big[\|{\QW}_{\cA}(x)\|_2^2\big]=\sum_i\Big(\E_x[\QW_{\cA,i}(x)]^2+\Var_x(\QW_{\cA,i}(x))\Big)=\|a\|_2^2+\sum_i\Var_x(\QW_{\cA,i}(x)).
\]
Therefore, it remains to bound the sum of variances of the query weights. This is proved in the following lemma.

\paragraph{The Stable Query Pattern Lemma.}
First consider a single address $i$. Choose a uniformly random query of $\cA$, measure its address just before the query, and accept if the measured address is $i$. On input $x$, this test accepts with probability $\QW_{\cA,i}(x)/q$. Its acceptance probability is therefore a bounded, low-degree polynomial in $x$. Since the test runs only a prefix of $\cA$, its expected query weight on each input bit is at most $h$. The hybrid argument then gives small influence for every bit, so the AA theorem~\cite{AA14,Tur26} bounds the variance of $\QW_{\cA,i}(x)/q$. However, summing separate bounds for the $N$ query weights would lose a factor of $N$, so we combine all the query weights into a single function. Specifically, we give each address $i$ an independent uniformly random \emph{label} $z_i\in\zo$, and we consider
\[
  g(x,z)=\frac1q\sum_i\QW_{\cA,i}(x)\cdot z_i,
\]
which is the acceptance probability of the algorithm with query access to $(x,z)$ that picks a uniformly random $t\in[q]$, runs $\cA$ until just before its $t$-th query, measures the query register to obtain an address $i$, and outputs $z_i$. This algorithm makes at most $q$ queries, so $g$ is a polynomial of degree at most $2q$ with values in $[0,1]$. Moreover, it queries $x$ only while running $\cA$, and it queries $z$ only in its last step, at address $i$ with probability $\QW_{\cA,i}(x)/q$. Consequently, its expected query weight is at most $h$ on every address of $x$ and at most $h/q$ on every address of $z$, and by the hybrid argument, every influence of $g$ is at most $4qh$. The AA theorem then gives $\Var_{x,z}(g(x,z))\le\poly(q)\cdot h^{\Omega(1)}$. On the other hand, for a fixed $x$, the labels are independent and uniform, so $\Var_z(g(x,z))=\|{\QW}_{\cA}(x)\|_2^2/(4q^2)$. Hence, by the law of total variance, the second moment $\E_x[\|{\QW}_{\cA}(x)\|_2^2]=4q^2\cdot\E_x[\Var_z(g(x,z))]$ is at most $4q^2\cdot\Var_{x,z}(g(x,z))$, and we obtain the following.

\begin{lemma}[Stable Query Pattern Lemma, informal version of \cref{lem:pattern}]
If $\E_x[\QW_{\cA,i}(x)]\le h$ for every $i\in[N]$, then $\E_x\big[\|{\QW}_{\cA}(x)\|_2^2\big]\le\poly(q)\cdot h^{\Omega(1)}$.
\end{lemma}

Therefore, the second moment is at most $\eps^4/(64q^2\log(2/\delta))$ for a sufficiently small $h=\poly(\eps/(q\log(1/\delta)))$. Thus $p>\delta/2$ would contradict the hybrid lower bound, so $p\le\delta/2$. Applying the same argument to the algorithm with its output bit flipped bounds the lower tail by $\delta/2$ as well, giving total failure probability at most $\delta$. This proves the Exponential Heavy-Variable Lemma.
\subsection{Impossibility of Public-Key Encryption in the QROM}\label{sec:overview-pke}
We now explain how our strong simulation theorem shows the impossibility of public-key encryption  in the quantum random oracle model. We consider a scheme $\PKE = (\KeyGen,\Enc,\Dec)$ for one-bit messages with quantum query access to a uniformly random function $H:\{0,1\}^n\to\{0,1\}$, and with classical public keys and classical secret keys. In this overview, we will only consider classical ciphertexts for simplicity, however, quantum ciphertext case follows by the same argument with minimal changes. We will let $\ell$ denote the length of the keys of the scheme, and let $q$ denote the total number of queries of $\Enc$ and $\Dec$. We will write $\gamma$ to denote the correctness error of the scheme, that is,
\[
  \gamma := \Pr\left[\Dec^H(\sk,\ct)\ne b\ :\ \begin{array}{l}H\text{ uniformly random}\\ (\pk,\sk)\samp\KeyGen^H\\ b\samp\zo\\ \ct\samp\Enc^H(\pk,b)\end{array}\right].
\]
Consider the security game for the scheme, where the challenger samples $(\pk^*,\sk^*)\samp\KeyGen^H$, $b^*\samp\zo$ and $\ct^*\samp\Enc^H(\pk^*,b^*)$, and the adversary receives $\pk^*,\ct^*$ and tries to predict $b^*$. We will construct an adversary such that, for any $\eps\in(0,1/2)$, it makes $\poly(q,\ell,1/\eps)$ queries  and correctly outputs $b^*$ with probability at least $1-\gamma-\eps$. Recall that in the random oracle model, only the number of queries of the adversary is bounded, and all other computation is free. Accordingly, our adversary makes few queries but runs in exponential time.

We now slowly build our impossibility proof starting with simpler cases.

\paragraph{Toy example: No oracles.}
Suppose the algorithms of $\PKE$ do not query $H$. In this case, there is a simple attack: the adversary samples from the output distribution of $\KeyGen$ conditioned on obtaining the same public key (that is, $\pk^*$), and it decrypts $\ct^*$ using the resulting secret key $\sk'$. Note that this sampling takes exponential time in general, but since $\KeyGen$ does not make queries to the random oracle, neither does the adversary. And our only goal is to build a query-bounded adversary (that can otherwise run in unbounded time). 

To see why the above attack works, observe that given $\pk^*$, the secret keys $\sk^*$ and $\sk'$ are independent and identically distributed, and $\ct^*$ depends on $\sk^*$ only through $\pk^*$. Hence
\[
  (\pk^*,\sk',\ct^*)\quad\text{has the same distribution as}\quad(\pk^*,\sk^*,\ct^*),
\]
and thus the adversary decrypts correctly with probability $1-\gamma$, just like the honest decryption algorithm.

\paragraph{Classical queries and perfect correctness.}
Suppose that the algorithms of $\PKE$ make classical queries to $H$. The output of $\KeyGen^H$ now also depends on the answers that it receives from the oracle, which creates another correlation between the encryptor and the decryptor. In particular, we can no longer sample from the output distribution of $\KeyGen^H$ conditioned on $\pk^*$ while staying within polynomial query bounds.

We now follow the proof of Brakerski, Katz, Segev, and Yerukhimovich~\cite{BKSY11} for this case. Observe that without making any queries, the adversary can \emph{make up} an execution of $\KeyGen$ that outputs $\pk^*$: it picks a secret key $\sk'$ and a \emph{query transcript} $\rho$, which assigns an answer $\rho(z)$ to each input $z$ in a set $\Domain(\rho)$, such that
\[
  \Pr\big[\KeyGen^\rho\text{ outputs }(\pk^*,\sk')\big]>0,
\]
where $\KeyGen^\rho$ denotes $\KeyGen$ with its queries answered according to $\rho$.

However, it is not clear which oracle the adversary should use to decrypt $\ct^*$ with $\sk'$. Indeed, the correctness of $\PKE$ only speaks about executions in which $\KeyGen$, $\Enc$, and $\Dec$ all use the \emph{same} oracle, whereas $\sk'$ was created with the made-up answers $\rho$, and $\ct^*$ was created with the real oracle $H$, which need not agree with $\rho$. A natural solution is to decrypt with the real oracle overwritten by the made-up answers, that is, with the oracle
\[
  H[\rho](z)=\begin{cases}\rho(z)&\text{if }z\in\Domain(\rho),\\ H(z)&\text{otherwise.}\end{cases}
\]
Note that the made-up execution of $\KeyGen$ is a valid execution for the oracle $H[\rho]$. Moreover, the real execution of $\Enc$ that produced $\ct^*$ is also a valid execution for the oracle $H[\rho]$, unless the following bad event occurs:
\[
  \begin{array}{@{}r@{\quad}l@{}}
    \mathsf{Conflict}(\rho): & \text{when challenger executed }\Enc(\pk^*,b^*)\text{, it queried an input}\\
    & z\in\Domain(\rho)\text{ with }\rho(z)\ne H(z).
  \end{array}
\]
Thus, unless $\mathsf{Conflict}(\rho)$ occurs, the adversary decrypts $\ct^*$ as in an execution of $\PKE$ where all three algorithms use the same oracle $H[\rho]$.

Now suppose that $\PKE$ is perfectly correct, that is, decryption never fails, for any oracle. Then, by the discussion above, the attack succeeds unless $\mathsf{Conflict}(\rho)$ occurs. To deal with $\mathsf{Conflict}(\rho)$, the adversary runs for many iterations,  checking the made-up answers that it has just used. In more detail, the adversary maintains a database $D$ of the real oracle answers that it has learned so far, which is initially empty, and in each iteration, it does the following.
\begin{enumerate}
  \item Pick a secret key $\sk_i$ and a query transcript $\rho_i$ on inputs outside $D$ such that $\KeyGen^{D\cup\rho_i}$ outputs $(\pk^*,\sk_i)$ with nonzero probability.
  \item Decrypt $\ct^*$ using $\sk_i$ and the oracle $H[\rho_i]$ to obtain $b'_i$.
  \item Query $H$ on all the inputs in $\Domain(\rho_i)$, and add the answers to $D$.
\end{enumerate}
Observe that each iteration, there are two options for $\rho_i$. Either $\mathsf{Conflict}(\rho_i)$ is false, in which case $b'_i=b^*$, or $\mathsf{Conflict}(\rho_i)$ is true, in which case the correct output $H(z)$ for one of the inputs $z$ that $\Enc$ queried and our $\rho_i$ got wrong will be added to the database. Our adversary will run for $2q+1$ iterations and will output the majority of $b'_1,\dots,b'_{2q+1}$. Since $\Enc$ makes $q$ queries, $\mathsf{Conflict}(\rho_i)$ can be true for at most $q$ many iterations, and thus the attack succeeds.

\paragraph{Correctness errors.}
Now suppose that $\PKE$ has a correctness error $\gamma>0$. Then step~1 may pick a secret key that decrypts badly, even if $\mathsf{Conflict}(\rho_i)$ never occurs. For example, $\KeyGen$ may decide to output $\sk = 0^\ell$ with probability $2^{-\ell}$, and $\Dec$ may output a random bit on $\sk = 0^\ell$. This increases $\gamma$ by at most $2^{-\ell}$, but Step~1 above may pick $\sk_i=0^\ell$ in every iteration. A natural fix is to sample $(\sk_i,\rho_i)$, like the adversary in our toy example: run $\KeyGen$, answering its queries outside $D$ with uniformly random made-up answers $\rho_i$, conditioned on its public key being $\pk^*$. This indeed works when $D$ contains the answers of $H$ on all the inputs that $\KeyGen$ is likely to have queried\footnote{Otherwise, the challenger's $\KeyGen$ and $\Enc$ may both query some $z\notin D$, so that $\ct^*$ and $\sk^*$ are correlated through $H(z)$. Since we sample $\sk_i$ given only $\pk^*$, it may then decrypt $\ct^*$ much worse than $\sk^*$, even if $\mathsf{Conflict}(\rho_i)$ does not occur. In contrast, with perfect correctness, every key that Step~1 picks decrypts correctly unless $\mathsf{Conflict}(\rho_i)$ occurs.} and Impagliazzo and Rudich~\cite{IR89} and Barak and Mahmoody~\cite{BM09} show how to create such a database $D$ when the scheme has classical queries.

\paragraph{Quantum key generation.}
If $\KeyGen$ makes quantum queries, however, it can query all the inputs in superposition and then it is unclear how to create such a database with polynomially many queries. The natural idea is to somehow simulate the quantum query algorithms with classical queries, but for algorithms with long outputs, this is provably not possible even for random oracles, as shown by Yamakawa and Zhandry~\cite{YZ24}. However, because the strong simulation theorem does apply to algorithms with 1-bit outputs, we instead consider the algorithm that tests the decryption correctness of a candidate secret key. We first describe this decryption error approach in the classical query case and will later use our simulation theorem to reduce the quantum query case to the classical setting.

\paragraph{Requiring a small decryption error.}
For keys $\pk,\sk$ and an oracle $G$, the \emph{decryption error} is
\[
  \derr_{\pk,\sk}(G)=\Pr\left[\Dec^G(\sk,\ct)\ne b\ :\ \begin{array}{l}b\samp\zo\\ \ct\samp\Enc^G(\pk,b)\end{array}\right],
\]
that is, the acceptance probability of the \emph{decryption tester} $E_{\pk,\sk}^G$, which encrypts a uniformly random bit $b$ with $\pk$, decrypts the result with $\sk$, and accepts if it does not obtain $b$. Our first idea is to change Step~1 as follows: pick a secret key $\sk_i$ and a query transcript $\rho_i$ of size $\poly(q,\ell,1/\eps)$ with inputs outside $D$, such that $\derr_{\pk^*,\sk_i}(H[\rho_i])$ is small. Such a pair exists: $(\sk^*,\emptyset)$ has decryption error $\derr_{\pk^*,\sk^*}(H)$, which is $\gamma$ in expectation. However, the adversary cannot check this condition, since it does not know $H$ outside $D$, and running the decryption tester for all $2^\ell$ secret keys would take exponentially many queries.

\paragraph{Treating the unknown answers as random.}
We therefore replace this condition with one that the adversary can check without queries, by treating the answers of $H$ outside $D$ as uniformly random. We call an oracle that agrees with $D$ and $\rho$ a \emph{completion} of $D\cup\rho$, and we say that a pair $(\sk,\rho)$ \emph{passes at threshold $s$} for a public key $\pk$ if
\[
  \Pr_{G\samp U(D\cup\rho)}\big[\derr_{\pk,\sk}(G)>s\big]\le t,
\]
where $U(D\cup\rho)$ is the uniform distribution over the completions of $D\cup\rho$, and $t$ is a small parameter. That is, $\sk$ decrypts with error at most $s$ on all but a $t$ fraction of the completions of $D\cup\rho$. Our final Step~1 picks the pair $(\sk_i,\rho_i)$ that passes at the smallest threshold $s_i$ for $\pk^*$. It remains to show that (i) with high probability, $\derr_{\pk^*,\sk_i}(H[\rho_i])\le s_i$, and (ii) the threshold $s_i$ is small.

\paragraph{Public keys that depend on the oracle.}
For (i), if $\pk^*$ were a fixed public key $\pk$, then $H[\rho_i]$ would be a uniformly random completion of $D\cup\rho_i$, so (i) would fail only for a set of \emph{bad} oracles $H$ of probability at most $t$. However, the challenger computed $\pk^*$ from $H$, so $\pk^*$ may be a public key for which $H$ is bad. We handle this with a union bound over all public keys, and later over all key pairs, by setting $t\ll2^{-2\ell}$. This is why we require a small decryption error on almost all completions, and not only on average.

\paragraph{The real secret key as a candidate.}
For (ii), it suffices to show that some pair, possibly unknown to the adversary, passes at a small threshold. The pair $(\sk^*,\emptyset)$ may not, since $\sk^*$ may decrypt badly on many completions of $D$. We therefore pair $\sk^*$ with a short query transcript $\hat\rho$ of real answers of $H$ that determine an estimate of its decryption error. Concretely, for fixed keys $\pk,\sk$, we run the decryption tester $E_{\pk,\sk}^H$ for $k=O(\log(1/\eta)/\eps^2)$ times, where $\eta=t^2$, and we let $\hat\rho$ be the query transcript of these runs on inputs outside $D$. These runs, and thus their estimate, are the same on every completion of $D\cup\hat\rho$, and given $\hat\rho$, the oracle $H$ is a uniformly random such completion. Hence, by a Chernoff bound and Markov's inequality, except with probability $O(t)$, the estimate is within $\eps$ of the decryption error on $H$ and on all but a $t$ fraction of the completions of $D\cup\hat\rho$. Thus, $(\sk,\hat\rho)$ passes at threshold $\derr_{\pk,\sk}(H)+2\eps$ for $\pk$. By the union bound, with high probability, $s_i\le\derr_{\pk^*,\sk^*}(H)+2\eps$, which is $\gamma+2\eps$ in expectation. Note that $\hat\rho$ is short, since $k$ grows only with $\log(1/\eta)$.

\paragraph{Encryption with the real oracle.}
Finally, $\ct^*$ was created with $H$. Unless $\mathsf{Conflict}(\rho_i)$ occurs, the challenger's $\Enc$ would have produced the same $\ct^*$ with $H[\rho_i]$. The adversary picks $(\sk_i,\rho_i)$ without looking at $\ct^*$, so decryption in iteration~$i$ fails with probability at most $\derr_{\pk^*,\sk_i}(H[\rho_i])+\Pr[\mathsf{Conflict}(\rho_i)]$. As before, $\mathsf{Conflict}(\rho_i)$ occurs in at most $q$ iterations. However, each iteration may now fail with probability about $\gamma$, and then the majority may fail with probability about $2\gamma$, so the adversary instead decrypts only in a uniformly random iteration $I$. With $R\ge q/\eps$ iterations, it errs with probability at most $\gamma+O(\eps)$.

\paragraph{Quantum queries: The full attack.}
We now handle the general case, where all the algorithms of $\PKE$ make quantum queries. The adversary is the same, with $R=O(q^2/\eps^2)$ iterations. Starting with an empty database $D$, it works as follows.
\begin{enumerate}
  \item For $i=1,\dots,R$: Among all secret keys $\sk$ and all short query transcripts $\rho$ on inputs outside $D$, pick the pair $(\sk_i,\rho_i)$ that passes at the smallest threshold $s_i$ for $\pk^*$. Then, query $H$ on all the inputs in $\Domain(\rho_i)$, and add the answers to $D$.
  \item Choose a uniformly random iteration $I$, and output $\Dec^{H[\rho_I]}(\sk_I,\ct^*)$.
\end{enumerate}
Since the attack is unchanged, only its analysis must be adapted. Fortunately, $\KeyGen$ enters only through $\gamma$ and the union bound, so its quantum queries are harmless. The main change is that the decryption tester $E_{\pk,\sk}$ now makes quantum queries, so its $k$ runs no longer give a short query transcript $\hat\rho$. We therefore replace these runs with a strong simulation of the tester.

Concretely, $E_{\pk,\sk}$ makes $q$ queries, has a 1-bit output, and accepts with probability $\derr_{\pk,\sk}(G)$. Thus, our strong simulation theorem (\cref{thm:main}), applied to the answers outside $D$, gives a deterministic classical algorithm $S$ that makes $\poly(q,1/\eps,\log(1/\eta))$ queries and satisfies
\[
  \Pr_{G\samp U(D)}\big[\,|S^G-\derr_{\pk,\sk}(G)|\ge\eps\,\big]\le\eta.
\]
We let $\hat\rho$ be the query transcript of $S^H$ on inputs outside $D$. Since $S$ is deterministic, it makes the same queries and gets the same answers on every completion of $D\cup\hat\rho$, so its output is the same on all of them. This is exactly the property of the $k$ runs that the classical argument used. Hence, with the output of $S^H$ in place of the fraction of failed runs, the classical argument shows that $(\sk,\hat\rho)$ passes at threshold $\derr_{\pk,\sk}(H)+2\eps$, except with probability $O(t)$. By the union bound over all key pairs, with high probability, $s_I\le\derr_{\pk^*,\sk^*}(H)+2\eps$. Moreover, $\hat\rho$ has $\poly(q,1/\eps,\log(1/\eta))=\poly(q,\ell,1/\eps)$ answers, so it is short. This is exactly where we need \emph{strong} simulation: the union bound forces $\eta=t^2\ll2^{-4\ell}$, and the simulation of~\cite{AA14,Tur26}, which makes $\poly(q,1/\eps,1/\eta)$ queries, would give a query transcript with $2^{\Omega(\ell)}$ answers.

Finally, we handle conflicts. In the classical case, $\mathsf{Conflict}(\rho_i)$ was true in at most $q$ iterations, since the challenger's $\Enc$ makes $q$ queries and the sets $\Domain(\rho_i)$ are disjoint. With quantum queries, we use query weights instead. Let $w_i$ be the total query weight that the challenger's run of $\Enc^H(\pk^*,b^*)$ puts on the inputs in $\Domain(\rho_i)$. Again, since the sets $\Domain(\rho_i)$ are disjoint, $\sum_iw_i\le q$. By the hybrid argument~\cite{BBBV97}, replacing $H$ with $H[\rho_i]$ in this run changes the probability that decryption fails by at most $O(\sqrt{q\cdot w_i})$. By the Cauchy--Schwarz inequality, this is $O(q/\sqrt R)=O(\eps)$ on average over $I$. Thus, the adversary errs with probability at most $\gamma+O(\eps)$. It makes $R\cdot\poly(q,\ell,1/\eps)=\poly(q,\ell,1/\eps)$ classical queries, plus the at most $q$ quantum queries of one run of $\Dec$.

\section{Related Work}\label{sec:related}

In this section, we discuss prior work on black-box separations of public-key encryption, in both the classical and the quantum setting.

\paragraph{Key agreement from random oracles.} Merkle's puzzles~\cite{Mer78} give a key-agreement protocol in the random oracle model in which the honest parties make $n$ queries and an eavesdropper needs about $n^2$ queries to learn the key. Impagliazzo and Rudich~\cite{IR89} showed that this gap can only be polynomial: an eavesdropper that makes polynomially many queries breaks every key-agreement protocol in this model, and hence every public-key encryption scheme. This was the first black-box separation of public-key encryption from one-way functions, and Reingold, Trevisan, and Vadhan~\cite{RTV04} later formalized the framework of such separations. Barak and Mahmoody~\cite{BM09} then showed that Merkle's protocol is optimal, by breaking every protocol in which the honest parties make $n$ queries with $O(n^2)$ queries. Later works studied the communication complexity of key agreement in this model~\cite{HMORY19}, and showed that random oracles are similarly limited for other two-party tasks~\cite{HOZ13,MMP14}.

\paragraph{Separations among public-key primitives.} A related line of work studies black-box separations between public-key encryption and other primitives, and between variants of public-key encryption. For example, oblivious transfer was separated from public-key encryption~\cite{GKMRV00}, trapdoor functions cannot be built from trapdoor predicates~\cite{GMR01}, and identity-based encryption cannot be built from trapdoor permutations~\cite{BPRVW08}, all in a black-box way. There is also evidence that security against chosen-ciphertext attacks does not follow from semantic security~\cite{GMM07}.

\paragraph{Decryption errors.} Classically, decryption errors can often be removed. Dwork, Naor, and Reingold~\cite{DNR04} and Holenstein and Renner~\cite{HR05} showed, under various conditions, how to turn a public-key encryption scheme with decryption errors into one with negligible error. Our attack does not need such transformations, since it handles the correctness error of the given scheme directly, even when the ciphertexts are quantum states.

\paragraph{The quantum setting.} With quantum communication, key agreement against a passive eavesdropper is possible without any computational assumption~\cite{BB84}. Thus, impossibility results in the QROM concern either protocols with classical communication or non-interactive primitives such as public-key encryption. Brassard et al.~\cite{BHKKLS11} studied Merkle puzzles when the honest parties and the eavesdropper are quantum. Austrin et al.~\cite{ACCFLM22} broke key agreement with classical communication and perfect completeness when one party makes only classical queries, and they reduced the case where both parties make quantum queries to a new conjecture called ``Polynomial Compatibility Conjecture''. For public-key encryption, Li, Li, Li, and Liu~\cite{LLLL25} ruled out schemes with classical keys and perfect correctness, even with quantum ciphertexts. Kitagawa, Nishimaki, Villanyi, and Yamakawa~\cite{KNVY26} studied key agreement with imperfect completeness in the QROM, and they proved impossibility in two restricted cases. For schemes with classical keys, our result removes both the assumption of perfect correctness and these restrictions.

Black-box separations in the quantum setting often require new techniques. For example, Hosoyamada and Yamakawa~\cite{HY20} separated collision resistance from one-wayness in the quantum setting. Strong simulation is a tool for such separations: it replaces the quantum queries to a random oracle with few classical queries, and its failure probability is small enough for a union bound over exponentially many objects. Blanc, Docter, Strassle, and Tan~\cite{BDST26} proved it for algorithms that make their queries in a constant number of rounds, and they showed that it follows from a conjecture about query weights. We prove this conjecture, and hence strong simulation, for all quantum query algorithms.

\paragraph{Quantum public keys and Microcrypt.} Our restriction to classical keys is necessary: with quantum public keys, public-key encryption can be built from one-way functions~\cite{BGHMSVW23,Col23,KMNY24}, and hence from a quantum random oracle. More broadly, quantum information allows some primitives that are classically separated from one-way functions to be built from them. For example, oblivious transfer and secure computation follow from one-way functions in a quantum world~\cite{GLSV21,BCKM21}. Some quantum primitives, such as commitments and signatures, can even be built from pseudorandom quantum states~\cite{MY22,AQY22}, which can exist relative to oracles that make classical cryptography impossible~\cite{Kre21,KQST23,KQT25}. Similarly, \c{C}akan~\cite{Cak26} constructs a classical oracle relative to which $\mathsf{P}=\mathsf{QCMA}$ and yet quantum cryptography, including one-way puzzles~\cite{KT24}, exists. In contrast, our result shows that a quantum random oracle does not give public-key encryption with classical keys, even when decryption may sometimes fail.

\section{Preliminaries}\label{sec:prelims}

In this section, we fix our notation and recall the definitions and results that we use throughout the paper.

\subsection{Notation}
For a positive integer $N$, we write $[N]=\{1,\dots,N\}$. We write $\log$ for the natural logarithm and $\log_2$ for the logarithm to base $2$. For a finite set $I$, $z\in\{0,1\}^I$, and $i\in I$, we write $z^{\oplus i}$ for $z$ with its $i$-th bit flipped. We write $x\leftarrow\mathcal{X}$ for a sample from a distribution $\mathcal{X}$, or a uniform sample if $\mathcal{X}$ is a finite set, and we indicate the probability space in the subscripts of $\Pr$, $\E$, and $\Var$.

\subsection{Influence}
For a finite set $I$, a function $g:\{0,1\}^I\to\mathbb{R}$, and $i\in I$, the influence of $i$ on $g$ is
\[
  \Inf_i(g)=\E_{z\leftarrow\{0,1\}^I}\big[(g(z)-g(z^{\oplus i}))^2\big],
\]
the expected squared change of $g$ when the $i$-th bit of a uniformly random input is flipped.

\subsection{Concentration Inequalities}
We use two concentration inequalities. The first applies to functions that change little when a single bit is flipped.

\begin{lemma}[McDiarmid's inequality~\cite{McD89}]\label{lem:mcdiarmid}
Let $I$ be a finite set, let $g:\{0,1\}^I\to\mathbb{R}$, and let $c_i\ge0$ for $i\in I$ satisfy $|g(z)-g(z^{\oplus i})|\le c_i$ for every $z\in\{0,1\}^I$ and $i\in I$. Then, for every $\lambda>0$,
\[
  \Pr_{z\leftarrow\{0,1\}^I}\Big[g(z)\le\E_{z'\leftarrow\{0,1\}^I}[g(z')]-\lambda\Big]\le\exp\Big(-\frac{2\lambda^2}{\sum_{i\in I}c_i^2}\Big),
\]
and the same bound holds for the probability that $g(z)\ge\E_{z'\leftarrow\{0,1\}^I}[g(z')]+\lambda$.
\end{lemma}

The second is the following form of Talagrand's convex-distance inequality, which allows the weight of each bit to depend on the input.

\begin{theorem}[Talagrand~\cite{Tal95}]\label{thm:tal}
Let $I$ be a finite set, and let $B\subseteq\{0,1\}^I$ satisfy $p=\Pr_{z\leftarrow\{0,1\}^I}[z\in B]>0$. For each $z\in\{0,1\}^I$, let $\alpha(z)\in[0,\infty)^I$ satisfy $\sum_{i\in I}\alpha_i(z)^2\le1$, and define
\[
  R(z)=\min_{y\in B}\ \sum_{i\in I:\,z_i\ne y_i}\alpha_i(z).
\]
Then $\E_{z\leftarrow\{0,1\}^I}\big[e^{R(z)^2/4}\big]\le1/p$.
\end{theorem}

\cref{thm:tal} follows from~\cite{Tal95}, since for each $z$, $R(z)$ is at most the convex distance from $z$ to $B$, which is the supremum of $\min_{y\in B}\sum_{i\in I:\,z_i\ne y_i}\alpha_i$ over all $\alpha\in[0,\infty)^I$ with $\sum_{i\in I}\alpha_i^2\le1$.

\subsection{Quantum Query Algorithms}
A quantum algorithm $\cA$ with query access to an input $x\in\{0,1\}^N$ applies unitaries that do not depend on $x$, interleaved with at most $q$ queries to the unitary $O_x$, which maps $\ket{i,b}\mapsto\ket{i,b\oplus x_i}$ for every address $i\in[N]$ and $b\in\{0,1\}$ on a query register and acts as the identity on all other registers. At the end, $\cA$ measures one qubit to produce its output bit. We write $\cA^x$ for $\cA$ run on input $x$ and $f_{\cA}(x)=\Pr[\cA^x=1]$ for its acceptance probability. Let $q_{\cA}\le q$ be the number of queries of $\cA$. For $t\in[q_{\cA}]$, we write $\ket{\psi_{\cA,t}(x)}$ for the state of $\cA^x$ immediately before its $t$-th query, and for $S\subseteq[N]$ we write $\Pi_S$ for the projection onto basis states whose query register holds an element of $S$, with $\Pi_i=\Pi_{\{i\}}$. The query weight of $\cA^x$ on $i\in[N]$ is
\[
  \QW_{\cA,i}(x)=\sum_{t\in[q_{\cA}]}\big\|\Pi_i\ket{\psi_{\cA,t}(x)}\big\|^2.
\]
Since $\sum_{i\in[N]}\|\Pi_i\ket{\psi}\|^2=1$ for every state $\ket{\psi}$, we have $\sum_{i\in[N]}\QW_{\cA,i}(x)\le q$. For a uniformly random input, we write
\[
  a_{\cA,i}=\E_{x\leftarrow\{0,1\}^N}\big[\QW_{\cA,i}(x)\big],\qquad\mu_{\cA}=\E_{x\leftarrow\{0,1\}^N}\big[f_{\cA}(x)\big]
\]
for the expected query weight on $i\in[N]$ and the expected acceptance probability.

\subsection{Databases}
A database is a partial assignment $D\subseteq[N]\times\{0,1\}$ that contains at most one pair $(i,b)$ for each $i\in[N]$, and its domain $\Domain(D)$ is the set of $i\in[N]$ that appear in $D$. An input $x$ is consistent with $D$ if $x_i=b$ for every $(i,b)\in D$, and $U(D)$ denotes the uniform distribution over inputs consistent with $D$. In particular, $U(\emptyset)$ is uniform over $\{0,1\}^N$. For a quantum algorithm $\cA$, a database $D$, and $i\in[N]$, we write
\[
  a_{\cA,i}(D)=\E_{x\leftarrow U(D)}\big[\QW_{\cA,i}(x)\big],\qquad \mu_{\cA}(D)=\E_{x\leftarrow U(D)}\big[f_{\cA}(x)\big]
\]
for the expected query weight on $i$ and the expected acceptance probability over inputs consistent with $D$. In particular, $a_{\cA,i}(\emptyset)=a_{\cA,i}$ and $\mu_{\cA}(\emptyset)=\mu_{\cA}$.

\subsection{The Polynomial Method and the Hybrid Argument}
We use the following two facts about quantum query algorithms. The first is the polynomial method, and the second is the hybrid argument, which bounds the change in acceptance probability by the query weight on the addresses where two inputs differ.

\begin{lemma}[Polynomial method~\cite{BBCMW01}]\label{lem:poly}
Let $\cA$ be a quantum algorithm that makes at most $q$ queries to an input $x\in\{0,1\}^N$. For every $t\in[q_{\cA}]$ and every $S\subseteq[N]$, the function $x\mapsto\|\Pi_S\ket{\psi_{\cA,t}(x)}\|^2$ is a real polynomial in $x_1,\dots,x_N$ of degree at most $2q$, and so is $f_{\cA}$.
\end{lemma}

\begin{lemma}[Hybrid argument~\cite{BBBV97}]\label{lem:hybrid}
Let $\cA$ be a quantum algorithm that makes at most $q$ queries to an input in $\{0,1\}^N$. For all $x,y\in\{0,1\}^N$,
\[
  |f_{\cA}(x)-f_{\cA}(y)|\le2\sqrt{q\cdot\sum_{i\in[N]:\,x_i\ne y_i}\QW_{\cA,i}(x)}.
\]
\end{lemma}

\addtocontents{toc}{\protect\setcounter{tocdepth}{1}}

\section{Stable Query Pattern Lemma}\label{sec:pattern}

In this section, we show that if every address has small expected query weight, then the expected sum of the squared query weights is small. This also bounds the sum of their variances, and we use this bound in \cref{sec:heavy} to prove the Exponential Heavy-Variable Lemma.

\begin{lemma}[Stable Query Pattern Lemma]\label{lem:pattern}
There is an absolute constant $C_1>0$ such that the following holds. Let $\cA$ be a quantum algorithm that makes at most $q\ge1$ queries to an input $x\in\{0,1\}^N$, and let $h>0$. If $\E_{x\leftarrow\{0,1\}^N}[\QW_{\cA,i}(x)]\le h$ for every $i\in[N]$, then
\[
  \sum_{i\in[N]}\Var_x\big(\QW_{\cA,i}(x)\big)
  \le \E_x\!\left[\sum_{i\in[N]}\QW_{\cA,i}(x)^2\right]
  \le C_1\cdot(q^{12}h)^{2/5},
\]
where $x$ is uniform on $\{0,1\}^N$.
\end{lemma}

The same statement holds, with the same proof, for an input $x\in\{0,1\}^I$ with any finite set $I$ of addresses, also when $\cA$ answers queries to addresses outside $I$ by fixed bits.

We derive \cref{lem:pattern} from Turturean's theorem, which we state with the normalization of influence from \cref{sec:prelims}.

\begin{theorem}[Turturean~\cite{Tur26}]\label{thm:tur}
There is an absolute constant $c_0>0$ such that the following holds. Let $I$ be a finite set and let $g:\{0,1\}^I\to[0,1]$ be a polynomial of degree at most $k\ge1$. If $\Var_{z\leftarrow\{0,1\}^I}(g(z))>0$, then there exists $i\in I$ such that
\[
  \Inf_i(g)\ge c_0\cdot\frac{\Var_{z\leftarrow\{0,1\}^I}(g(z))^{5/2}}{k^6}.
\]
\end{theorem}

\begin{proof}[Proof of \cref{lem:pattern}]
For $i\in[N]$, write $W_i(x)=\QW_{\cA,i}(x)$. We give each address $i\in[N]$ a label bit $z_i\in\{0,1\}$, and we regard the data bits $x$ and the label bits $z$ as two disjoint parts of one input $(x,z)\in\{0,1\}^N\times\{0,1\}^N$.\footnote{For the form of the lemma with an input $x\in\{0,1\}^I$, only the addresses in $I$ get label bits, and the algorithm below outputs $0$ when it measures an address outside $I$.}

Consider the following algorithm with query access to $(x,z)$. It chooses $t$ uniformly from $[q]$, and we call the resulting execution branch $t$. If $t>q_{\cA}$, it outputs $0$. Otherwise, it runs $\cA^x$ until just before its $t$-th query, measures the query register to obtain an address $i$, and outputs $z_i$. Branch $t$ makes $t-1$ data queries and one label query, since measuring $i$ and outputting $z_i$ can be implemented by querying $z$ into the output qubit and then measuring it. Averaged over $t$, the acceptance probability is
\[
    g(x,z)=\frac{1}{q}\sum_{i\in[N]}W_i(x)z_i.
\]
Each branch makes at most $q$ queries, so \cref{lem:poly} gives a polynomial of degree at most $2q$ in the joint input for each branch. Their average $g$ has the same degree bound and takes values in $[0,1]$.

Take $x$ and $z$ independently uniform on $\{0,1\}^N$. For a data or label address $j$, let $W_j^{(t)}(x,z)$ be its query weight in branch $t$. Applying \cref{lem:hybrid} to each branch and using $(\E_t u_t)^2\le\E_t[u_t^2]$ for the change in acceptance probability gives
\[
    \Inf_j(g)\le 4q\,\E_{x,z,t}\!\left[W_j^{(t)}(x,z)\right].
\]
For the address of a data bit $x_i$, every branch runs only a prefix of $\cA^x$, so the expected query weight on it is at most $\E_x W_i(x)\le h$. For the address of a label bit $z_i$, averaging over $t$ gives expected query weight $\E_x W_i(x)/q\le h/q$. Thus every influence is at most $4qh$. By \cref{thm:tur},
\[
    \Var_{x,z}(g)\le \left(\frac{4qh(2q)^6}{c_0}\right)^{2/5}
    =\left(\frac{256q^7h}{c_0}\right)^{2/5}.
\]
The bound also holds when $g$ has zero variance.

For fixed $x$, the labels are independent fair bits, so
$\Var_z(g(x,z))=\sum_{i\in[N]}W_i(x)^2/(4q^2)$. The law of total variance now gives
\[
\begin{aligned}
    \sum_{i\in[N]}\Var_x(W_i(x))
    &\le \E_x\sum_{i\in[N]}W_i(x)^2
     =4q^2\,\E_x\Var_z(g(x,z))\\
    &\le 4q^2\,\Var_{x,z}(g)
     \le 4(256/c_0)^{2/5}(q^{12}h)^{2/5}.
\end{aligned}
\]
This proves the lemma with any $C_1\ge 4(256/c_0)^{2/5}$.
\end{proof}

\section{Exponential Heavy-Variable Lemma}\label{sec:heavy}

In this section, we prove that if every address has small expected query weight, then $f_{\cA}(x)$ is within $\eps$ of its expectation on all but a $\delta$ fraction of the inputs $x$, for a threshold that depends on $\delta$ only through $\log^{5/2}(2/\delta)$, so that $\delta$ may be exponentially small at a polynomial cost.

\begin{lemma}[Exponential Heavy-Variable Lemma]\label{lem:heavy}
There is an absolute constant $\kappa_0\in(0,1]$ such that the following holds. Let $\cA$ be a quantum algorithm that makes at most $q\ge1$ queries to an input $x\in\{0,1\}^N$, let $\eps,\delta\in(0,1)$, and set
\[
  h=\frac{\kappa_0\cdot\eps^{10}}{q^{17}\cdot\log^{5/2}(2/\delta)}.
\]
If $\E_{x\leftarrow\{0,1\}^N}[\QW_{\cA,i}(x)]\le h$ for every $i\in[N]$, then
\[
  \Pr_{x\leftarrow\{0,1\}^N}\Big[\,\Big|f_{\cA}(x)-\E_{x'\leftarrow\{0,1\}^N}\big[f_{\cA}(x')\big]\Big|<\eps\,\Big]\ge1-\delta.
\]
\end{lemma}

The same statement holds, with the same proof, for an input $x\in\{0,1\}^I$ with any finite set $I$ of addresses, also when $\cA$ answers queries to addresses outside $I$ by fixed bits. \Cref{sec:sim} uses this form after fixing the bits that the simulator has queried.

\begin{remark}\label{rem:bdst}
For $\eps=1/6$, \cref{lem:heavy} implies the exponential heavy-variable conjecture of Blanc et al.~\cite[Conjecture~2]{BDST26}. Indeed, suppose that $f_{\cA}(x)\ge2/3$ and $f_{\cA}(x)\le1/3$ each hold with probability at least $\delta'\in(0,1)$ over $x\leftarrow\{0,1\}^N$. Let $\mu=\E_{x\leftarrow\{0,1\}^N}[f_{\cA}(x)]$. If $\mu\le1/2$, the first event implies $f_{\cA}(x)-\mu\ge1/6$. Otherwise, the second event implies $\mu-f_{\cA}(x)>1/6$. In both cases, $|f_{\cA}(x)-\mu|\ge1/6$ with probability at least $\delta'>\delta'/2$, so the conclusion of \cref{lem:heavy} with $\eps=1/6$ and $\delta=\delta'/2$ fails. Hence its hypothesis fails, that is, some $i\in[N]$ satisfies $\E_{x\leftarrow\{0,1\}^N}[\QW_{\cA,i}(x)]>\kappa_0\cdot6^{-10}\cdot q^{-17}\cdot\log^{-5/2}(4/\delta')$. Since the two events are disjoint, $\delta'\le1/2$, so $\log(4/\delta')\le3\log(1/\delta')$, and this lower bound has the form $\poly(1/(q\log(1/\delta')))$. Blanc et al.~\cite[Remark~2.1]{BDST26} showed that this conjecture implies strong simulation, and we give a self-contained proof of strong simulation in \cref{sec:sim}.
\end{remark}

We prove \cref{lem:heavy} in \cref{sec:talagrand} by combining the Stable Query Pattern Lemma (\cref{lem:pattern}) with the hybrid argument and Talagrand's inequality.

\subsection{Proof of the Exponential Heavy-Variable Lemma}\label{sec:talagrand}

We now prove \cref{lem:heavy}. We set $\kappa_0=(64\,(C_1+1))^{-5/2}\in(0,1]$, where $C_1$ is the constant of \cref{lem:pattern}. Fix $\cA$, $q$, $\eps$, $\delta$, and $h$ as in \cref{lem:heavy}, and assume that $a_{\cA,i}\le h$ for every $i\in[N]$. We first show that
\begin{equation}\label{eq:upper-tail}
  \Pr_{x\leftarrow\{0,1\}^N}\big[f_{\cA}(x)\ge\mu_{\cA}+\eps\big]\le\delta/2.
\end{equation}
To this end, let
\[
  \ev{BAD}=\big\{y\in\{0,1\}^N:\ f_{\cA}(y)\ge\mu_{\cA}+\eps\big\},
\]
and let $p=\Pr_{x\leftarrow\{0,1\}^N}[x\in\ev{BAD}]$. If $p=0$, then~\eqref{eq:upper-tail} holds, so assume that $p>0$. To bound $p$, we measure how far a random input is from $\ev{BAD}$ in the distance weighted by its query weights. We bound the expectation of this distance from below using the hybrid argument and from above using Talagrand's inequality, and comparing the two bounds shows that $p$ is small. For every input $x$, let
\[
  \dist(x)=\min_{y\in\ev{BAD}}\ \sum_{i\in[N]:\,x_i\ne y_i}\QW_{\cA,i}(x).
\]

\paragraph{Lower bound from the hybrid argument.}
For every input $x$, choose $y(x)\in\ev{BAD}$ that attains the minimum in $\dist(x)$. \cref{lem:hybrid} gives
\[
  f_{\cA}(y(x))-f_{\cA}(x)\le2\sqrt{q\cdot\dist(x)}.
\]
Every input in $\ev{BAD}$ has acceptance probability at least $\mu_{\cA}+\eps$, whereas $f_{\cA}(x)$ has expectation $\mu_{\cA}$ over $x\leftarrow\{0,1\}^N$. Averaging the last inequality over $x\leftarrow\{0,1\}^N$ and applying Jensen's inequality to the concave square root, we obtain
\[
  \eps\le\E_{x\leftarrow\{0,1\}^N}\big[f_{\cA}(y(x))-f_{\cA}(x)\big]\le2\,\E_{x\leftarrow\{0,1\}^N}\Big[\sqrt{q\cdot\dist(x)}\Big]\le2\sqrt{q\cdot\E_{x\leftarrow\{0,1\}^N}[\dist(x)]},
\]
and therefore
\begin{equation}\label{eq:dist-lower}
  \E_{x\leftarrow\{0,1\}^N}\big[\dist(x)\big]\ge\frac{\eps^2}{4q}.
\end{equation}

\paragraph{Upper bound from Talagrand's inequality.}
To apply Talagrand's inequality (\cref{thm:tal}), we normalize the query weights by their own Euclidean norm, which is possible for every input. For an input $x$, let
\[
  s(x)=\Big(\sum_{i\in[N]}\QW_{\cA,i}(x)^2\Big)^{1/2},\qquad
  R(x)=\min_{y\in\ev{BAD}}\ \sum_{i\in[N]:\,x_i\ne y_i}\frac{\QW_{\cA,i}(x)}{s(x)},
\]
where we set $R(x)=0$ if $s(x)=0$. Then $R(x)$ is the quantity of \cref{thm:tal} for $I=[N]$, the set $B=\ev{BAD}$ of probability $p$, and the weights $\alpha_i(x)=\QW_{\cA,i}(x)/s(x)$ (with $\alpha(x)=0$ if $s(x)=0$), which have Euclidean norm at most $1$. Moreover, $\dist(x)=s(x)\cdot R(x)$ for every $x$. If $s(x)>0$, this follows by factoring $s(x)$ out of the minimum, and if $s(x)=0$, then every query weight is $0$, so both sides are $0$. \cref{thm:tal} and Jensen's inequality for the concave logarithm give
\[
  \E_{x\leftarrow\{0,1\}^N}\big[R(x)^2\big]=4\,\E_{x\leftarrow\{0,1\}^N}\big[\log e^{R(x)^2/4}\big]\le4\log\E_{x\leftarrow\{0,1\}^N}\big[e^{R(x)^2/4}\big]\le4\log(1/p).
\]
By the Cauchy--Schwarz inequality, it follows that
\begin{equation}\label{eq:dist-upper}
\begin{aligned}
  \E_{x\leftarrow\{0,1\}^N}\big[\dist(x)\big]=\E_{x\leftarrow\{0,1\}^N}\big[s(x)R(x)\big]
  &\le\sqrt{\E_{x\leftarrow\{0,1\}^N}[s(x)^2]\cdot\E_{x\leftarrow\{0,1\}^N}[R(x)^2]}\\
  &\le\sqrt{4\,\E_{x\leftarrow\{0,1\}^N}[s(x)^2]\cdot\log(1/p)}.
\end{aligned}
\end{equation}

\paragraph{Comparing the two bounds.}
Combining~\eqref{eq:dist-lower} and~\eqref{eq:dist-upper}, we obtain $\eps^2/(4q)\le\big(4\,\E_{x\leftarrow\{0,1\}^N}[s(x)^2]\cdot\log(1/p)\big)^{1/2}$. Since $\eps>0$, this shows in particular that $\E_{x\leftarrow\{0,1\}^N}[s(x)^2]>0$ and $p<1$, and squaring and rearranging gives
\begin{equation}\label{eq:tail-exponent}
  \log(1/p)\ge\frac{\eps^4}{64\,q^2\cdot\E_{x\leftarrow\{0,1\}^N}[s(x)^2]}.
\end{equation}
By the definition of $s(x)$ and \cref{lem:pattern},
\[
  \E_x[s(x)^2]=\E_x\sum_{i\in[N]}\QW_{\cA,i}(x)^2
  \le C_1(q^{12}h)^{2/5}
  =\frac{C_1\kappa_0^{2/5}\eps^4}{q^2\log(2/\delta)}
  \le\frac{\eps^4}{64q^2\log(2/\delta)}.
\]
The equality uses the choice of $h$, and the final inequality follows from $\kappa_0^{2/5}=1/(64(C_1+1))$. Substituting into~\eqref{eq:tail-exponent} gives $\log(1/p)\ge\log(2/\delta)$, hence $p\le\delta/2$. This proves~\eqref{eq:upper-tail}.

\paragraph{Lower tail.}
Let $\bar{\cA}$ be the algorithm that runs $\cA$ and outputs the negation of its output bit. Then $\bar{\cA}$ makes the same queries as $\cA$ on every input, so $\QW_{\bar{\cA},i}=\QW_{\cA,i}$ and $a_{\bar{\cA},i}=a_{\cA,i}\le h$ for every $i\in[N]$, while $f_{\bar{\cA}}=1-f_{\cA}$ and $\mu_{\bar{\cA}}=1-\mu_{\cA}$. Applying~\eqref{eq:upper-tail} to $\bar{\cA}$ gives $\Pr_{x\leftarrow\{0,1\}^N}[f_{\cA}(x)\le\mu_{\cA}-\eps]\le\delta/2$. By a union bound with~\eqref{eq:upper-tail},
\[
  \Pr_{x\leftarrow\{0,1\}^N}\big[\,|f_{\cA}(x)-\mu_{\cA}|\ge\eps\,\big]\le\delta,
\]
which proves \cref{lem:heavy}.

\section{Strong Simulation Theorem}\label{sec:sim}

In this section, we use the Exponential Heavy-Variable Lemma to prove the following strong simulation theorem.

\begin{theorem}\label{thm:main}
Let $\cA$ be a quantum algorithm that makes at most $q\ge1$ queries to an input $x\in\{0,1\}^N$. For every $\eps,\delta\in(0,1/2)$, there is a deterministic classical algorithm $\Sim$ that makes at most $O(q^{18}\cdot\eps^{-10}\cdot\log^{7/2}(1/\delta))$ queries to $x$ on every input and satisfies
\[
  \Pr_{x\leftarrow\{0,1\}^N}\big[\,|\Sim^x-f_{\cA}(x)|<\eps\,\big]\ge1-\delta.
\]
If $\cA$ has circuit size $T$, there is a quantum algorithm $\QSim$ that makes at most $O(q^{18}\cdot\eps^{-10}\cdot\log^{7/2}(1/\delta))$ classical queries to $x$ in every execution on every input, runs in time $\poly(T,\log N,1/\eps,\log(1/\delta))$, and satisfies the same bound, where the probability is over $x\leftarrow\{0,1\}^N$ and the internal randomness of $\QSim$.
\end{theorem}

Up to the exact polynomial, the statement for $\Sim$ also follows from the work of Blanc, Docter, Strassle, and Tan~\cite{BDST26}. They showed that their exponential heavy-variable conjecture implies strong simulation~\cite[Remark~2.1]{BDST26}, and \cref{lem:heavy} implies this conjecture (\cref{rem:bdst}). We nevertheless give a full proof, for three reasons. First, it keeps the paper self-contained. Second, it gives explicit bounds. Third, \cref{sec:pke,sec:complexity} use the simulators and their analysis in the forms below. Our simulator $\Sim$ follows the simulator of Blanc et al., which queries addresses with large expected query weight and then outputs the expected acceptance probability. However, they bound its number of queries with the Azuma--Hoeffding inequality, whereas we apply Markov's inequality to blocks of queries (\cref{clm:block}).

A union bound over auxiliary inputs extends \cref{thm:main} to simultaneous approximation on all auxiliary inputs of a given length.

\begin{corollary}\label{cor:inputs}
Let $\cA$ be a quantum algorithm with query access to an input $x\in\{0,1\}^N$ and with an auxiliary input $z\in\{0,1\}^m$ that makes at most $q\ge1$ queries to $x$ for every $z$. For every $\eps,\delta\in(0,1/2)$, there is a deterministic classical algorithm $\Sim$ that makes at most $O(q^{18}\cdot\eps^{-10}\cdot(m+\log(1/\delta))^{7/2})$ queries to $x$ for every $x$ and $z$ and satisfies
\[
  \Pr_{x\leftarrow\{0,1\}^N}\big[\,\forall z\in\{0,1\}^m:\ |\Sim^x(z)-\Pr[\cA^x(z)=1]|<\eps\,\big]\ge1-\delta.
\]
If $\cA$ has circuit size $T$, there is a quantum algorithm $\QSim$ that makes at most the same number of classical queries to $x$ in every execution for every $x$ and $z$, runs in time $\poly(T,m,\log N,1/\eps,\log(1/\delta))$ for each $z$, and satisfies the same bound, where the probability is over $x\leftarrow\{0,1\}^N$ and the internal randomness of one execution of $\QSim$ for each $z$.
\end{corollary}

We first show that \cref{cor:inputs} follows from \cref{thm:main}.

\begin{proof}[Proof of \cref{cor:inputs}]
On auxiliary input $z$, apply \cref{thm:main} to $\cA(z)$ with accuracy $\eps$ and failure probability $\delta/2^m$. A union bound over the $2^m$ auxiliary inputs proves the simultaneous approximation bound for each simulator, and the query and running-time bounds follow from $\log(2^m/\delta)=m\log2+\log(1/\delta)$.
\end{proof}

For the rest of this section, let $\cA$ be a quantum algorithm that makes at most $q\ge1$ queries to $x\in\{0,1\}^N$, and let $\eps,\delta\in(0,1/2)$. The simulator $\Sim$ queries addresses whose expected query weight exceeds a threshold $h$, the simulator $\QSim$ queries addresses whose estimated expected query weight is large, and both stop after at most $K=c\ell$ queries. Their analyses split these queries into $c$ blocks of $\ell$ queries each. We write $D$ for the current database of a simulator and $d$, $d'$, $d_0$, $d(\tau)$ for fixed databases. Let $\kappa_0$ be the constant of \cref{lem:heavy}, and set
\[
  \kappa=2^{-10}\kappa_0,\qquad L=\log(4/\delta),\qquad h=\frac{\kappa\cdot\eps^{10}}{q^{17}\cdot L^{5/2}},
\]
\[
  \ell=\lceil8q/h\rceil,\qquad c=\lceil\log_2(4/\delta)\rceil,\qquad K=c\ell.
\]
Then $h$ is the threshold of \cref{lem:heavy} for accuracy $\eps/2$ and failure probability $\delta/2$. Since $\kappa\le1$, $\eps<1$, and $L>1$, we have $h\le1\le q$, and hence $\ell\le9q/h$. Moreover, since $L\ge\log8$, we have $c\le L/\log2+1\le2L$. Hence
\begin{equation}\label{eq:K-bound}
  K\le\frac{18\,q\,L}{h}=18\kappa^{-1}\cdot q^{18}\cdot\eps^{-10}\cdot L^{7/2},
\end{equation}
which is $O(q^{18}\cdot\eps^{-10}\cdot\log^{7/2}(1/\delta))$, since $L\le3\log(1/\delta)$ for $\delta<1/2$.

\paragraph{Applying \texorpdfstring{\cref{lem:heavy}}{the Exponential Heavy-Variable Lemma} after fixing bits.}
Our simulators apply \cref{lem:heavy} to $\cA$ after fixing the bits recorded in their database, which is possible because the remaining bits are still independent and uniform. Let $d$ be a database such that $a_{\cA,i}(d)\le h$ for every $i\in[N]\setminus\Domain(d)$, let $I=[N]\setminus\Domain(d)$, and for $z\in\{0,1\}^I$ let $x(z)$ be the input that agrees with $d$ on $\Domain(d)$ and with $z$ on $I$. Let $\cA|_d$ be the algorithm with query access to $z\in\{0,1\}^I$ that runs $\cA$ and answers queries to addresses in $\Domain(d)$ by the bits recorded in $d$, so that each of its queries acts as $O_{x(z)}$. Then $\cA|_d$ makes at most $q$ queries, its state before its $t$-th query on input $z$ is $\ket{\psi_{\cA,t}(x(z))}$, and hence $\QW_{\cA|_d,i}(z)=\QW_{\cA,i}(x(z))$ for every $i\in I$ and $f_{\cA|_d}(z)=f_{\cA}(x(z))$. Moreover, $x(z)$ has distribution $U(d)$ when $z\leftarrow\{0,1\}^I$. Consequently, $\E_{z\leftarrow\{0,1\}^I}[\QW_{\cA|_d,i}(z)]=a_{\cA,i}(d)\le h$ for every $i\in I$ and $\E_{z\leftarrow\{0,1\}^I}[f_{\cA|_d}(z)]=\mu_{\cA}(d)$, so \cref{lem:heavy}, in the form for the set $I$ of addresses noted after its statement, gives
\begin{equation}\label{eq:heavy-applied}
  \Pr_{x\leftarrow U(d)}\big[\,|f_{\cA}(x)-\mu_{\cA}(d)|\ge\eps/2\,\big]\le\delta/2.
\end{equation}

\subsection{The Classical Simulator}\label{sec:classical}

Our simulator queries, one at a time, addresses whose expected query weight given the answers seen so far exceeds $h$. Once no such address remains, \eqref{eq:heavy-applied} applies to its database.

\begin{algbox}{$\Sim^x(\cA,\eps,\delta)$}
\item Set $D=\emptyset$.
\item If $a_{\cA,i}(D)\le h$ for every $i\in[N]\setminus\Domain(D)$, output $\mu_{\cA}(D)$ and halt.
\item If $|D|=K$, output $0$ and halt.
\item Let $i$ be the smallest element of $[N]\setminus\Domain(D)$ with $a_{\cA,i}(D)>h$. Query $x_i$, add $(i,x_i)$ to $D$, and return to Step~2.
\end{algbox}

The simulator computes $a_{\cA,i}(D)$ and $\mu_{\cA}(D)$ from $\cA$ and $D$ without querying $x$, so only Step~4 queries $x$, and $\Sim$ makes at most $K$ queries on every input. By~\eqref{eq:K-bound}, this is the query bound of \cref{thm:main}.

To analyze accuracy, we compare $\Sim$ with the procedure $\Sim_\infty$ obtained by deleting Step~3, whose final database always satisfies the condition in Step~2, so that~\eqref{eq:heavy-applied} applies to it, and we write $Q_\infty(x)$ for the number of queries that $\Sim_\infty$ makes on input $x$. Each iteration of $\Sim_\infty$ adds an element to $\Domain(D)$, so $\Sim_\infty$ halts on every input. The executions of $\Sim$ and $\Sim_\infty$ on $x$ coincide unless $\Sim$ halts in Step~3. This happens only if $|D|=K$ and some $i\in[N]\setminus\Domain(D)$ has $a_{\cA,i}(D)>h$, in which case $\Sim_\infty$ makes a $(K+1)$-st query, so $Q_\infty(x)>K$. The following claim, which we prove in \cref{sec:query-bound}, bounds the probability of this event.

\begin{claim}\label{clm:query-count}
The number of queries of $\Sim_\infty$ satisfies
\[
  \Pr_{x\leftarrow\{0,1\}^N}\big[Q_\infty(x)\ge K\big]\le\delta/4.
\]
\end{claim}

\paragraph{Accuracy of $\Sim$.}
Let $D_{\mathrm{fin}}(x)$ be the database at which $\Sim_\infty$ halts on input $x$, let $\cD$ be the set of databases $d$ with $\Pr_{x\leftarrow\{0,1\}^N}[D_{\mathrm{fin}}(x)=d]>0$, and fix $d\in\cD$. Since $\Sim_\infty$ is deterministic and each of its decisions depends only on the current database, an input $x$ satisfies $D_{\mathrm{fin}}(x)=d$ if and only if $x$ is consistent with $d$. Indeed, if $D_{\mathrm{fin}}(x_0)=d$ and $x$ is consistent with $d$, then induction on the iterations shows that $\Sim_\infty$ queries the same addresses on $x$ and on $x_0$ and receives the same answers, since every queried address lies in $\Domain(d)$. Consequently, conditioned on $D_{\mathrm{fin}}(x)=d$, the input has distribution $U(d)$. Moreover, $d$ satisfies the condition in Step~2, so~\eqref{eq:heavy-applied} applies to $d$. Hence
\begin{align*}
  \Pr_{x\leftarrow\{0,1\}^N}\big[\,|\Sim_\infty^x-f_{\cA}(x)|\ge\eps/2\,\big]
  &=\sum_{d\in\cD}\Pr_{x\leftarrow\{0,1\}^N}\big[D_{\mathrm{fin}}(x)=d\big]\cdot\Pr_{x\leftarrow U(d)}\big[\,|\mu_{\cA}(d)-f_{\cA}(x)|\ge\eps/2\,\big]\\
  &\le\delta/2.
\end{align*}
If $|\Sim^x-f_{\cA}(x)|\ge\eps$, then either the executions of $\Sim$ and $\Sim_\infty$ on $x$ differ, which requires $Q_\infty(x)>K$, or $|\Sim_\infty^x-f_{\cA}(x)|\ge\eps>\eps/2$. \cref{clm:query-count} and the last display therefore give
\[
  \Pr_{x\leftarrow\{0,1\}^N}\big[\,|\Sim^x-f_{\cA}(x)|\ge\eps\,\big]\le\delta/4+\delta/2<\delta.
\]
Together with the query bound, this proves the statement of \cref{thm:main} for $\Sim$. It remains to prove \cref{clm:query-count} and to construct $\QSim$, which we do in \cref{sec:query-bound,sec:quantum}.

\subsection{Proof of \texorpdfstring{\cref{clm:query-count}}{the Query Bound}}\label{sec:query-bound}

We bound the number of queries with the potential function
\[
  \Phi_{\cA}(D)=\E_{x\leftarrow U(D)}\Big[\sum_{i\in[N]\setminus\Domain(D)}\QW_{\cA,i}(x)\Big]=\sum_{i\in[N]\setminus\Domain(D)}a_{\cA,i}(D)\in[0,q],
\]
which is the total expected query weight on the addresses that have not been queried.
Querying an address removes its expected query weight from $\Phi_{\cA}$, while on average over the answer the other terms do not change. Indeed, let $i\in[N]\setminus\Domain(D)$. When $x\leftarrow U(D)$, the answer $x_i$ is uniform in $\{0,1\}$, and for every $i'\in[N]\setminus(\Domain(D)\cup\{i\})$, total expectation gives $\E_{b\leftarrow\{0,1\}}[a_{\cA,i'}(D\cup\{(i,b)\})]=a_{\cA,i'}(D)$. Hence
\begin{equation}\label{eq:potential-drop}
  \E_{b\leftarrow\{0,1\}}\big[\Phi_{\cA}(D\cup\{(i,b)\})\big]=\Phi_{\cA}(D)-a_{\cA,i}(D).
\end{equation}
Since $\Sim_\infty$ queries only addresses $i$ with $a_{\cA,i}(D)>h$ and $0\le\Phi_{\cA}\le q$, this identity suggests that $\Sim_\infty$ makes about $q/h$ queries. The following claim makes this precise for one block of $\ell$ iterations from an arbitrary starting database, which allows us to restart the argument. For a database $d$ and an input $x$ consistent with $d$, let $Q_\infty(x;d)$ be the number of queries that $\Sim_\infty$ makes on input $x$ when Step~1 sets $D=d$ instead of $D=\emptyset$, so that $Q_\infty(x)=Q_\infty(x;\emptyset)$.

\begin{claim}\label{clm:block}
For every database $d$,
\[
  \Pr_{x\leftarrow U(d)}\big[Q_\infty(x;d)\ge\ell\big]\le\frac{q}{h\ell}\le\frac18.
\]
\end{claim}

\begin{proof}
Run $\Sim_\infty$ from $d$ on $x\leftarrow U(d)$, and index its iterations by $k\ge1$. Let $D_0=d$, let $D_k$ be the database after iteration $k$, where $D_k=D_{k-1}$ if $\Sim_\infty$ has halted before iteration $k$, and let $\ev{ADDED}_k$ be the event that iteration $k$ adds an element, that is, $Q_\infty(x;d)\ge k$. Fix $k\ge1$ and a database $d'$ with $\Pr_{x\leftarrow U(d)}[D_{k-1}=d']>0$. As in the accuracy analysis, conditioned on $D_{k-1}=d'$, the input has distribution $U(d')$, and whether $\ev{ADDED}_k$ occurs is determined by $d'$. If it does not occur, then $D_k=d'$. Otherwise, $\Sim_\infty$ queries some $i\in[N]\setminus\Domain(d')$ with $a_{\cA,i}(d')>h$, and~\eqref{eq:potential-drop} gives $\E_{x\leftarrow U(d)}[\Phi_{\cA}(D_k)\mid D_{k-1}=d']<\Phi_{\cA}(d')-h$. Averaging over $d'$, we obtain
\[
  \E_{x\leftarrow U(d)}\big[\Phi_{\cA}(D_{k-1})-\Phi_{\cA}(D_k)\big]\ge h\cdot\Pr_{x\leftarrow U(d)}\big[\ev{ADDED}_k\big].
\]
Summing over $k\in[\ell]$ telescopes the potential differences. Since $\ev{ADDED}_\ell\subseteq\ev{ADDED}_k$ for $k\le\ell$ and $0\le\Phi_{\cA}\le q$, we obtain
\[
  h\ell\cdot\Pr_{x\leftarrow U(d)}\big[\ev{ADDED}_\ell\big]\le h\sum_{k=1}^\ell\Pr_{x\leftarrow U(d)}\big[\ev{ADDED}_k\big]\le\Phi_{\cA}(d)-\E_{x\leftarrow U(d)}\big[\Phi_{\cA}(D_\ell)\big]\le q.
\]
Finally, $q/(h\ell)\le1/8$ since $\ell\ge8q/h$.
\end{proof}

We now prove \cref{clm:query-count} by applying \cref{clm:block} to consecutive blocks of $\ell$ iterations, starting from $D_0=\emptyset$ and $x\leftarrow\{0,1\}^N$, with $D_k$ and $\ev{ADDED}_k$ as in the proof of \cref{clm:block}. Let $j\ge2$, and fix a database $d'$ with $|d'|=(j-1)\ell$ and $\Pr_{x\leftarrow\{0,1\}^N}[D_{(j-1)\ell}=d']>0$. Conditioned on $D_{(j-1)\ell}=d'$, the input has distribution $U(d')$ and the remaining execution is that of $\Sim_\infty$ started from $d'$, so \cref{clm:block} gives
\[
  \Pr_{x\leftarrow\{0,1\}^N}\big[\ev{ADDED}_{j\ell}\mid D_{(j-1)\ell}=d'\big]=\Pr_{x\leftarrow U(d')}\big[Q_\infty(x;d')\ge\ell\big]\le\frac18.
\]
Moreover, the event $\ev{ADDED}_{j\ell}$ is contained in $\ev{ADDED}_{(j-1)\ell}$, which holds exactly when $|D_{(j-1)\ell}|=(j-1)\ell$. Averaging over $d'$ therefore gives
\[
  \Pr_{x\leftarrow\{0,1\}^N}\big[\ev{ADDED}_{j\ell}\big]\le\frac18\Pr_{x\leftarrow\{0,1\}^N}\big[\ev{ADDED}_{(j-1)\ell}\big].
\]
Since \cref{clm:block} with $d=\emptyset$ also gives $\Pr_{x\leftarrow\{0,1\}^N}[\ev{ADDED}_\ell]\le1/8$, induction on $j$ yields
\[
  \Pr_{x\leftarrow\{0,1\}^N}\big[Q_\infty(x)\ge K\big]=\Pr_{x\leftarrow\{0,1\}^N}\big[\ev{ADDED}_{c\ell}\big]\le8^{-c}\le\delta/4,
\]
which proves \cref{clm:query-count}.

\subsection{Quantum Polynomial-Time Implementation}\label{sec:quantum}

The simulator $\Sim$ computes $a_{\cA,i}(D)$ for all $i\in[N]$ and $\mu_{\cA}(D)$ exactly, which may take time exponential in $N$. We now implement it in quantum polynomial time. Instead of computing $a_{\cA,i}(D)$, the quantum simulator estimates $a_{\cA,i}(D)/q$ by the frequency of $i$ among query addresses sampled from runs of $\cA$ on simulated inputs, and it estimates $\mu_{\cA}(D)$ by the frequency of acceptance. It suffices to simulate the input by a $2q$-wise independent function, since every quantity that we estimate is the expectation of a polynomial of degree at most $2q$ in the input.

Each execution of Step~2 below samples $M$ query addresses, the final estimate uses $J$ samples, and $\zeta$ bounds the failure probability of each of the at most $K+1$ executions of Step~3. With $L$, $h$, $\ell$, $c$, and $K$ as above, set
\[
  \zeta=\frac{\delta}{8(K+1)},\qquad M=q\cdot\Big\lceil\frac{64}{h}\cdot\log\frac{2N}{\zeta}\Big\rceil,\qquad J=\Big\lceil\frac{8L}{\eps^2}\Big\rceil.
\]
For a database $D$, let $U_{2q}(D)$ be the distribution of the function $y:[N]\to\{0,1\}$ obtained by sampling a $2q$-wise independent function from $[N]$ to $\{0,1\}$ and then setting $y_i=b$ for every $(i,b)\in D$. For $n=\lceil\log_2(2N)\rceil$, the standard construction from polynomials of degree at most $2q-1$ over the field with $2^n$ elements has evaluation time $O(qn^2)$.

\begin{algbox}{$\QSim^x(\cA,\eps,\delta)$}
\item Set $D=\emptyset$.
\item For each $t\in[q]$, repeat the following $M/q$ times independently: sample $y\leftarrow U_{2q}(D)$, run $\cA^y$ until just before its $t$-th query, and measure the query register. If $t>q_{\cA}$, record $\bot$ instead. Denote the resulting $M$ outcomes by $Z_1,\dots,Z_M$.
\item For each $i\in[N]$ that occurs among $Z_1,\dots,Z_M$, compute $\hat p_i=\frac1M\sum_{s=1}^M\mathbf{1}[Z_s=i]$, and let
\[
  \cC=\Big\{i\in[N]\setminus\Domain(D):\ i\text{ occurs among }Z_1,\dots,Z_M\text{ and }\hat p_i\ge\frac{3h}{4q}\Big\}.
\]
\item If $\cC=\emptyset$, sample $y_j\leftarrow U_{2q}(D)$ and $b_j\leftarrow \cA^{y_j}$ independently for each $j\in[J]$, output $\hat\mu=\frac1J\sum_{j=1}^Jb_j$, and halt.
\item If $|D|=K$, output $0$ and halt.
\item Let $i$ be the smallest element of $\cC$. Query $x_i$, add $(i,x_i)$ to $D$, and return to Step~2.
\end{algbox}

Only Step~6 queries $x$, so every execution of $\QSim$ makes at most $K$ classical queries to $x$, which is the query bound of \cref{thm:main}. We next show that the output is accurate except with probability $\delta$.

\paragraph{Query selection.}
For a fixed database $d$, let $\cZ_{\cA}(d)$ be the joint distribution of the samples $Z=(Z_1,\dots,Z_M)$ in Step~2 when $D=d$. By \cref{lem:poly}, the probability of each measurement outcome in Steps~2 and~4 is a polynomial of degree at most $2q$ in the input, and each monomial of degree at most $2q$ has the same expectation under $U_{2q}(d)$ and $U(d)$. Since the measurement before the $t$-th query yields $i$ with probability $\|\Pi_i\ket{\psi_{\cA,t}(y)}\|^2$, summing over $t\in[q_{\cA}]$ and using the definition of $\QW_{\cA,i}(y)$ gives
\[
  \E_{Z\leftarrow\cZ_{\cA}(d)}\big[\hat p_i\big]=\frac{a_{\cA,i}(d)}{q}\quad\text{for every }i\in[N],\qquad\Pr_{y\leftarrow U_{2q}(d),\ b\leftarrow \cA^y}[b=1]=\mu_{\cA}(d),
\]
where $\hat p_i=0$ if $i$ does not occur in $Z$. Both the analysis of the query cutoff and the accuracy analysis rely on the following error bound for Step~3.

\begin{claim}\label{clm:selection}
For every database $d$, the set $\cC$ computed in Step~3 with $D=d$ satisfies
\[
  \Pr_{Z\leftarrow\cZ_{\cA}(d)}\Big[\exists i\in\cC:\ a_{\cA,i}(d)<h/2,\ \text{ or }\ \cC=\emptyset\text{ and }\exists i\in[N]\setminus\Domain(d):\ a_{\cA,i}(d)>h\Big]\le\zeta.
\]
\end{claim}

\begin{proof}
The samples in $Z$ are independent but not identically distributed. Writing $p_i=a_{\cA,i}(d)/q$, multiplicative Chernoff bounds for $M\hat p_i$, a sum of $M$ independent indicators with expectation $Mp_i$, give
\[
  p_i<\frac{h}{2q}\implies\Pr_{Z\leftarrow\cZ_{\cA}(d)}\Big[\hat p_i\ge\frac{3h}{4q}\Big]\le e^{-Mh/(32q)},\qquad
  p_i>\frac hq\implies\Pr_{Z\leftarrow\cZ_{\cA}(d)}\Big[\hat p_i<\frac{3h}{4q}\Big]\le e^{-Mh/(32q)},
\]
where the first bound applies $\Pr[X\ge\frac32\mu^+]\le e^{-\mu^+/12}$ to $X=M\hat p_i$ and $\mu^+=Mh/(2q)\ge\E[X]$, and the second uses that the lower-tail bound $\exp(-(Mp_i-3Mh/(4q))^2/(2Mp_i))$ decreases in $Mp_i\ge Mh/q$, where it equals $e^{-Mh/(32q)}$. The event in the claim requires one of these two deviations for some $i\in[N]\setminus\Domain(d)$, so a union bound over the at most $2N$ possibilities and $M\ge(64q/h)\log(2N/\zeta)$ bound its probability by
\[
  2N\cdot e^{-Mh/(32q)}\le2N\cdot\Big(\frac{\zeta}{2N}\Big)^2=\frac{\zeta^2}{2N}\le\zeta.\qedhere
\]
\end{proof}

\paragraph{Probability of reaching the query cutoff.}
As for $\Sim$, we first analyze the procedure $\QSim_\infty$ obtained from $\QSim$ by deleting Step~5. Run it from an arbitrary database $d_0$ on $x\leftarrow U(d_0)$, with internal randomness $r$ independent of $x$. We let $r$ determine the outcomes of all measurements, so that every sampled function and every measurement outcome is determined by $r$ and the database at the time of sampling. Index the iterations by $k\ge1$, let $D_0=d_0$, and let $D_k$ be the database after iteration $k$. Let $I_k$ be the address queried in iteration $k$, with $I_k=\bot$ and $D_k=D_{k-1}$ if $\QSim_\infty$ halts in iteration $k$ or before, and let $\ev{ADDED}_k=\{I_k\ne\bot\}$. Let $\mathrm{Tr}_k$ be the transcript before iteration $k$, consisting of the internal randomness used so far and the answers to the queries, and fix a transcript $\tau$ with $\Pr_{x\leftarrow U(d_0),\,r}[\mathrm{Tr}_k=\tau]>0$, recording a database $d$. For fixed internal randomness, the execution depends on $x$ only through the answers recorded in the transcript, so the inputs that produce $\tau$ are exactly those consistent with $d$. Hence, conditioned on $\mathrm{Tr}_k=\tau$, the input has distribution $U(d)$. Since the samples in iteration $k$ depend only on $d$ and fresh randomness, this remains true after also conditioning on $I_k$.

Hence~\eqref{eq:potential-drop}, applied with the potential $\Phi_{\cA}$ from \cref{sec:query-bound}, gives
\begin{align*}
  \E_{x\leftarrow U(d_0),\,r}\big[\Phi_{\cA}(D_{k-1})-\Phi_{\cA}(D_k)\mid\mathrm{Tr}_k=\tau\big]
  &=\sum_{i\in[N]\setminus\Domain(d)}\Pr_{x\leftarrow U(d_0),\,r}\big[I_k=i\mid\mathrm{Tr}_k=\tau\big]\cdot a_{\cA,i}(d)\\
  &\ge\frac h2\Big(\Pr_{x\leftarrow U(d_0),\,r}\big[\ev{ADDED}_k\mid\mathrm{Tr}_k=\tau\big]-\zeta\Big).
\end{align*}
For the last inequality, every $a_{\cA,i}(d)$ is nonnegative, and \cref{clm:selection} bounds the conditional probability, given $\mathrm{Tr}_k=\tau$, that $I_k\ne\bot$ and $a_{\cA,I_k}(d)<h/2$ by $\zeta$. Averaging over $\tau$ and summing over the first $\ell$ iterations telescopes the potential differences, and since $\ev{ADDED}_\ell\subseteq\ev{ADDED}_k$ for $k\le\ell$, we obtain
\begin{align*}
  q\ge\Phi_{\cA}(d_0)-\E_{x\leftarrow U(d_0),\,r}\big[\Phi_{\cA}(D_\ell)\big]
  &\ge\frac h2\Big(\sum_{k=1}^\ell\Pr_{x\leftarrow U(d_0),\,r}\big[\ev{ADDED}_k\big]-\ell\zeta\Big)\\
  &\ge\frac{h\ell}2\Big(\Pr_{x\leftarrow U(d_0),\,r}\big[\ev{ADDED}_\ell\big]-\zeta\Big).
\end{align*}
Hence, from every starting database $d_0$,
\[
  \Pr_{x\leftarrow U(d_0),\,r}\big[\ev{ADDED}_\ell\big]\le\frac{2q}{h\ell}+\zeta\le\frac14+\frac14=\frac12.
\]
Now start from $d_0=\emptyset$ with $x\leftarrow\{0,1\}^N$. Let $j\ge2$, and fix a value $\tau$ that $\mathrm{Tr}_{(j-1)\ell+1}$ takes with positive probability and that records a database $d$ with $|d|=(j-1)\ell$. By the argument above, conditioned on $\mathrm{Tr}_{(j-1)\ell+1}=\tau$, the input has distribution $U(d)$, and the rest of the execution is that of $\QSim_\infty$ started from $d$ with fresh randomness. Hence the last display gives
\[
  \Pr_{x\leftarrow\{0,1\}^N,\,r}\big[\ev{ADDED}_{j\ell}\mid\mathrm{Tr}_{(j-1)\ell+1}=\tau\big]\le\frac12.
\] Since $\ev{ADDED}_{j\ell}\subseteq\ev{ADDED}_{(j-1)\ell}$, and $\ev{ADDED}_{(j-1)\ell}$ holds exactly when the database recorded in $\mathrm{Tr}_{(j-1)\ell+1}$ has $(j-1)\ell$ elements, averaging over $\tau$ gives
\[
  \Pr_{x\leftarrow\{0,1\}^N,\,r}\big[\ev{ADDED}_{j\ell}\big]\le\frac12\Pr_{x\leftarrow\{0,1\}^N,\,r}\big[\ev{ADDED}_{(j-1)\ell}\big],
\]
and therefore, by induction on $j$, with the case $j=1$ given by the bound above for $d_0=\emptyset$, we have $\Pr_{x\leftarrow\{0,1\}^N,\,r}[\ev{ADDED}_{j\ell}]\le2^{-j}$. Let $\ev{ABORT}$ be the event that $\QSim$ outputs $0$ in Step~5. With the same internal randomness, $\QSim$ and $\QSim_\infty$ run identically until $\QSim$ aborts, and $\ev{ABORT}$ requires $\QSim_\infty$ to add more than $K=c\ell$ elements. Therefore
\[
  \Pr_{x\leftarrow\{0,1\}^N,\,r}\big[\ev{ABORT}\big]\le\Pr_{x\leftarrow\{0,1\}^N,\,r}\big[\ev{ADDED}_{c\ell}\big]\le2^{-c}\le\delta/4.
\]

\paragraph{Accuracy of the output.}
Let $\mathrm{Tr}$ be the transcript of $\QSim$ when it begins the estimation in Step~4 or aborts in Step~5, and for a transcript $\tau$ let $d(\tau)$ be the database recorded in $\tau$. Besides $\ev{ABORT}$, we bound the probability of three error events. The first is the event
\[
  \ev{BAD}_{\mathrm{stop}}=\big\{\text{estimation begins in Step~4 and }\exists i\in[N]\setminus\Domain(d(\mathrm{Tr})):\ a_{\cA,i}(d(\mathrm{Tr}))>h\big\},
\]
in which the simulator stops while some address outside the domain of its database still has large expected query weight.
Step~3 is executed at most $K+1$ times, and with the same internal randomness $\QSim$ and $\QSim_\infty$ agree until $\QSim$ halts. For $k\in[K+1]$ and every value $\tau$ of $\mathrm{Tr}_k$ at which iteration $k$ executes Step~3, the samples in that step have distribution $\cZ_{\cA}(d(\tau))$ conditioned on $\mathrm{Tr}_k=\tau$, so \cref{clm:selection} bounds by $\zeta$ the conditional probability that this step returns $\cC=\emptyset$ while some $i\in[N]\setminus\Domain(d(\tau))$ has $a_{\cA,i}(d(\tau))>h$. Averaging over $\tau$ and taking a union bound over $k$ gives
\[
  \Pr_{x\leftarrow\{0,1\}^N,\,r}\big[\ev{BAD}_{\mathrm{stop}}\big]\le(K+1)\zeta=\delta/8.
\]
The second is that $f_{\cA}(x)$ is far from $\mu_{\cA}(d(\mathrm{Tr}))$ although no address has large expected query weight. Let $H$ be the set of transcripts $\tau$ at which estimation begins in Step~4 and $a_{\cA,i}(d(\tau))\le h$ for every $i\in[N]\setminus\Domain(d(\tau))$, and let
\[
  \ev{BAD}_{\mathrm{conc}}=\big\{\mathrm{Tr}\in H\text{ and }|f_{\cA}(x)-\mu_{\cA}(d(\mathrm{Tr}))|\ge\eps/2\big\}.
\]
As for $\mathrm{Tr}_k$, the inputs that produce $\tau$ are exactly those consistent with $d(\tau)$, so conditioned on $\mathrm{Tr}=\tau$, the input has distribution $U(d(\tau))$, and~\eqref{eq:heavy-applied} gives
\[
  \Pr_{x\leftarrow\{0,1\}^N,\,r}\big[\ev{BAD}_{\mathrm{conc}}\big]
  =\sum_{\tau\in H}\Pr_{x\leftarrow\{0,1\}^N,\,r}\big[\mathrm{Tr}=\tau\big]\cdot\Pr_{x\leftarrow U(d(\tau))}\Big[\,|f_{\cA}(x)-\mu_{\cA}(d(\tau))|\ge\eps/2\Big]\le\delta/2.
\]
The third is the event
\[
  \ev{BAD}_{\mathrm{est}}=\big\{\text{estimation begins in Step~4 and }|\hat\mu-\mu_{\cA}(d(\mathrm{Tr}))|\ge\eps/2\big\},
\]
in which the final estimate is inaccurate.
For each transcript $\tau$ at which estimation begins, the $J$ output bits in Step~4 are sampled with fresh randomness and are independent with expectation $\mu_{\cA}(d(\tau))$, so Hoeffding's inequality gives
\[
  \Pr_{\substack{y_j\leftarrow U_{2q}(d(\tau)),\ b_j\leftarrow \cA^{y_j}\\ j\in[J]}}\Big[\,\Big|\frac1J\sum_{j=1}^Jb_j-\mu_{\cA}(d(\tau))\Big|\ge\frac\eps2\Big]\le2e^{-J\eps^2/2}\le2e^{-4L}\le\delta/8.
\]
Averaging over $\tau$ with weights $\Pr_{x\leftarrow\{0,1\}^N,\,r}[\mathrm{Tr}=\tau]$ gives $\Pr_{x\leftarrow\{0,1\}^N,\,r}[\ev{BAD}_{\mathrm{est}}]\le\delta/8$. If none of $\ev{ABORT}$, $\ev{BAD}_{\mathrm{stop}}$, $\ev{BAD}_{\mathrm{conc}}$, and $\ev{BAD}_{\mathrm{est}}$ occurs, then estimation begins at a transcript in $H$, and the triangle inequality shows that the output differs from $f_{\cA}(x)$ by less than $\eps/2+\eps/2=\eps$. By a union bound,
\[
  \Pr_{x\leftarrow\{0,1\}^N,\,r}\big[\,|\QSim^x(\cA,\eps,\delta)-f_{\cA}(x)|\ge\eps\,\big]\le\frac\delta4+\frac\delta8+\frac\delta2+\frac\delta8=\delta.
\]

\paragraph{Running time.}
Each sampled run of $\cA$ uses at most $T$ gates of $\cA$ and at most $q$ evaluations of a function $y\leftarrow U_{2q}(D)$. Evaluating its $2q$-wise independent part costs $O(qn^2)$ time, and applying the values in $D$ costs $O(|D|\cdot n)$ time, so one run takes time at most $C_{\mathrm{run}}\cdot(T+q^2n^2+qKn)$ for an absolute constant $C_{\mathrm{run}}$. The simulator performs at most $(K+1)M$ such runs in Step~2 and $J$ runs in Step~4. Moreover, for an absolute constant $C_{\mathrm{count}}$, sorting the sampled query addresses and checking their membership in $D$ takes time at most $C_{\mathrm{count}}\cdot Mn\cdot(\log_2M+K+1)$ in each execution of Step~3. By the choice of the parameters,
\[
  M\le\frac{65\,q}{h}\cdot\log\frac{2N}{\zeta}=65\kappa^{-1}\cdot q^{18}\cdot\eps^{-10}\cdot L^{5/2}\cdot\log\frac{16N(K+1)}{\delta},\qquad
  J\le\frac{9L}{\eps^2},
\]
and $K$ satisfies~\eqref{eq:K-bound}. Since $\log(2N/\zeta)=\log(16N(K+1)/\delta)\le3+n+2K$, $\log_2(65q/h)\le\log_2K+4$, and $K\ge8$, we have
\[
  \log_2M\le\log_2(65q/h)+\log_2\log(2N/\zeta)\le(\log_2K+4)+\log_2(3+n+2K)\le4(n+K),
\]
so the counting in all executions of Step~3 takes time at most $(K+1)\cdot C_{\mathrm{count}}\cdot Mn\cdot(4n+5K+1)\le5\,C_{\mathrm{count}}\cdot(K+1)M\cdot(q^2n^2+qKn)$. Hence the total running time is at most
\[
  (C_{\mathrm{run}}+5\,C_{\mathrm{count}})\cdot\big((K+1)M+J\big)\cdot\big(T+q^2n^2+qKn\big).
\]
Since $\cA$ makes at most $T$ queries, we may assume that $q\le T$, as replacing $q$ by $\min\{q,T\}$ only decreases every bound. Hence, this is polynomial in $T$, $\log N$, $1/\eps$, and $\log(1/\delta)$, which completes the proof of \cref{thm:main}.

\section{Impossibility of Public-Key Encryption in the QROM}\label{sec:pke}

In this section, we use the Strong Simulation Theorem to prove the following theorem.

\begin{theorem}\label{thm:pke}
Let $(\KeyGen,\Enc,\Dec)$ be a public-key encryption scheme for one-bit messages with oracle access to a function $H:\{0,1\}^n\to\{0,1\}$. Suppose that its public and secret keys are classical strings of length $\ell$, and that $\Enc$ and $\Dec$ make at most $q_\Enc$ and $q_\Dec$ quantum queries to $H$, where $q=q_\Enc+q_\Dec\ge1$. The ciphertext may be a quantum state, and $\KeyGen$ may make any number of quantum queries. Suppose that
\[
  \Pr\big[\Dec^H(\sk,c)\ne b\ :\ H,\ (\pk,\sk)\leftarrow\KeyGen^H,\ b\leftarrow\{0,1\},\ c\leftarrow\Enc^H(\pk,b)\big]\le\gamma,
\]
where $H$ is uniformly random. For every $\eps\in(0,1/2)$, there is a computationally unbounded adversary $\Attack$ that, on input a public key and a ciphertext, makes at most $O(q^{20}\cdot\eps^{-12}\cdot(\ell+\log(q/\eps))^{7/2})$ classical queries and $q_\Dec$ quantum queries to $H$, and satisfies
\[
  \Pr\big[\Attack^H(\pk,c)=b\ :\ H,\ (\pk,\sk)\leftarrow\KeyGen^H,\ b\leftarrow\{0,1\},\ c\leftarrow\Enc^H(\pk,b)\big]\ge1-\gamma-\eps.
\]
\end{theorem}

For the rest of this section, fix a scheme, $\gamma$, $q$, $\ell$, and $\eps$ that satisfy the assumptions of \cref{thm:pke}. For a function $G$ and a database $\rho$, we write $G[\rho]$ for the function that agrees with $\rho$ on $\Domain(\rho)$ and with $G$ elsewhere.

\paragraph{The decryption error.}
For $\pk,\sk\in\{0,1\}^\ell$, let $E_{\pk,\sk}$ be the quantum algorithm with oracle $G$ that samples $b\leftarrow\{0,1\}$, computes $c\leftarrow\Enc^G(\pk,b)$, and outputs $1$ if $\Dec^G(\sk,c)\ne b$. It makes at most $q$ queries, and its acceptance probability
\[
  \derr_{\pk,\sk}(G)=f_{E_{\pk,\sk}}(G)=\Pr\big[\Dec^G(\sk,c)\ne b\ :\ b\leftarrow\{0,1\},\ c\leftarrow\Enc^G(\pk,b)\big]
\]
is the decryption error of $\sk$ on $G$. The correctness assumption states that $\E[\derr_{\pk,\sk}(H)]\le\gamma$, where $H$ is uniformly random and $(\pk,\sk)\leftarrow\KeyGen^H$.

\paragraph{Simulation after fixing values.}
Let $d$ be a database, let $\pk,\sk\in\{0,1\}^\ell$, and let $\eps',\eta\in(0,1/2)$. Applying \cref{thm:main} to $E_{\pk,\sk}$ with the values on $\Domain(d)$ fixed to $d$ yields a deterministic classical algorithm $S$ that queries only inputs outside $\Domain(d)$, makes $O(q^{18}\cdot\eps'^{-10}\cdot\log^{7/2}(1/\eta))$ queries, and satisfies
\begin{equation}\label{eq:pke-sim}
  \Pr_{G\leftarrow U(d)}\big[\,|S^G-\derr_{\pk,\sk}(G)|<\eps'\,\big]\ge1-\eta.
\end{equation}

\subsection{The Attack}\label{sec:attack}

Set
\[
  R=\Big\lceil\frac{100\,q^2}{\eps^2}\Big\rceil,\qquad t=\frac{\eps}{100\cdot2^{2\ell}\cdot R},\qquad\eta=t^2,
\]
and let $W=O(q^{18}\cdot\eps^{-10}\cdot\log^{7/2}(1/\eta))$ be the number of queries of the simulator from~\eqref{eq:pke-sim} with accuracy $\eps'=\eps/10$ and failure probability $\eta$. For $\pk,\sk\in\{0,1\}^\ell$, a database $d$, and $s\in\R$, we say that $\sk$ \emph{passes at threshold $s$} given $d$ if
\begin{equation}\label{eq:pass}
  \Pr_{G\leftarrow U(d)}\big[\derr_{\pk,\sk}(G)>s\big]\le t,
\end{equation}
and we write
\[
  \bnd_{\pk,\sk}(d)=\min\big\{s\in\R\ :\ \sk\text{ passes at threshold }s\text{ given }d\big\}.
\]
Computing $\bnd_{\pk,\sk}(d)$ requires no query to $H$.

\begin{algbox}{$\Attack^H(\pk,c)$}
\item Set $D_0=\emptyset$.
\item For $i=1,\dots,R$, consider all pairs $(\sk',\rho)$ such that $\sk'\in\{0,1\}^\ell$ and $\rho$ is a database with $|\rho|\le W$ and $\Domain(\rho)\cap\Domain(D_{i-1})=\emptyset$. Let $(\sk_i,\rho_i)$ be the first of these pairs, in a fixed order, that minimizes $\bnd_{\pk,\sk'}(D_{i-1}\cup\rho)$. Query $H$ classically on every input in $\Domain(\rho_i)$, and set $D_i=D_{i-1}\cup\{(z,H(z)):z\in\Domain(\rho_i)\}$.
\item Choose $I\leftarrow[R]$, and output $\Dec^{H[\rho_I]}(\sk_I,c)$.
\end{algbox}

For $i\in[R]$, we write
\[
  H_i=H[\rho_i]\qquad\text{and}\qquad s_i=\bnd_{\pk,\sk_i}(D_{i-1}\cup\rho_i).
\]
Step~2 is deterministic and does not use the ciphertext. Since $\Domain(\rho_i)\cap\Domain(D_{i-1})=\emptyset$ and $\Domain(\rho_{i'})\subseteq\Domain(D_{i-1})$ for $i'<i$, the sets $\Domain(\rho_1),\dots,\Domain(\rho_R)$ are pairwise disjoint.

\paragraph{Query complexity.}
Step~2 makes at most $RW$ classical queries. Step~3 makes $q_\Dec$ quantum queries, since the attack knows $H$ on $\Domain(\rho_I)$ and can therefore answer each query of $\Dec$ to $H_I$ with one query to $H$. Since $\log(1/\eta)=2\log(1/t)$ and $\log(1/t)=O(\ell+\log(q/\eps))$, we have
\[
  RW=O\big(q^{20}\cdot\eps^{-12}\cdot(\ell+\log(q/\eps))^{7/2}\big),
\]
which is the query bound of \cref{thm:pke}.

\subsection{Analysis of the Attack}\label{sec:attack-analysis}

For a function $H$ and a public key $\pk$, let $(\sk_i,\rho_i,H_i,s_i)_{i\in[R]}$ and $(D_i)_{i\in[R]}$ be computed by Step~2 on input $\pk$ with oracle $H$, and let
\begin{equation}\label{eq:pke-fail}
  \fail(H,\pk)=\Pr\big[\Dec^{H_I}(\sk_I,c)\ne b\ :\ I\leftarrow[R],\ b\leftarrow\{0,1\},\ c\leftarrow\Enc^H(\pk,b)\big]
\end{equation}
be the probability that the attack errs on $H$ and $\pk$.

Fix $\pk\in\{0,1\}^\ell$ and $i\in[R]$, let $H$ be uniformly random, and let $d$ be a database that $D_{i-1}$ takes with positive probability. Since Step~2 is deterministic and its choices in each iteration depend only on $\pk$ and the current database, $D_{i-1}=d$ if and only if $H$ is consistent with $d$. Consequently, conditioned on $D_{i-1}=d$,
\begin{equation}\label{eq:pke-uniform}
  H\text{ has distribution }U(d),\text{ and }d\text{ determines }\sk_i,\ \rho_i,\text{ and }s_i.
\end{equation}

We first show that $s_i$ bounds the decryption error of $\sk_i$ on $H_i$.

\begin{claim}\label{clm:valid}
For all $\pk\in\{0,1\}^\ell$ and $i\in[R]$,
\[
  \Pr_H\big[\derr_{\pk,\sk_i}(H_i)>s_i\big]\le t.
\]
\end{claim}

\begin{proof}
Condition on $D_{i-1}=d$. By~\eqref{eq:pke-uniform}, $H$ has distribution $U(d)$, and $\sk_i$, $\rho_i$, and $s_i=\bnd_{\pk,\sk_i}(d\cup\rho_i)$ are fixed. Since $\Domain(\rho_i)\cap\Domain(d)=\emptyset$, the function $H_i=H[\rho_i]$ has distribution $U(d\cup\rho_i)$, and $\sk_i$ passes at threshold $s_i$ given $d\cup\rho_i$. Hence, by~\eqref{eq:pass},
\[
  \Pr_H\big[\derr_{\pk,\sk_i}(H_i)>s_i\ \big|\ D_{i-1}=d\big]=\Pr_{G\leftarrow U(d\cup\rho_i)}\big[\derr_{\pk,\sk_i}(G)>s_i\big]\le t.
\]
Averaging over $d$ proves the claim.
\end{proof}

Next, we show that $s_i$ is small. We prove the following claim in \cref{sec:pke-small}.

\begin{claim}\label{clm:small}
For all $\pk,\sk\in\{0,1\}^\ell$ and $i\in[R]$,
\[
  \Pr_H\big[s_i\ge\derr_{\pk,\sk}(H)+\eps/4\big]\le2t.
\]
\end{claim}

Since the keys generated by $\KeyGen^H$ depend on $H$, we extend \cref{clm:valid,clm:small} to all keys by a union bound. Fix $\pk$, $\sk$, and $i$. If $\derr_{\pk,\sk_i}(H_i)\ge\derr_{\pk,\sk}(H)+\eps/4$, then $\derr_{\pk,\sk_i}(H_i)>s_i$ or $s_i\ge\derr_{\pk,\sk}(H)+\eps/4$, which has probability at most $t+2t=3t$ by the two claims. A union bound over the $2^{2\ell}$ pairs of keys and the $R$ iterations therefore gives
\begin{equation}\label{eq:pke-keys}
  \Pr_H\big[\,\exists\,\pk,\sk\in\{0,1\}^\ell,\ i\in[R]:\ \derr_{\pk,\sk_i}(H_i)\ge\derr_{\pk,\sk}(H)+\eps/4\,\big]\le2^{2\ell}\cdot R\cdot3t\le\frac\eps4.
\end{equation}

Finally, the challenge ciphertext is encrypted with $H$, whereas the attack decrypts with $H_I$. We prove the following claim in \cref{sec:pke-challenge}.

\begin{claim}\label{clm:challenge}
For every function $H$ and every public key $\pk$,
\[
  \fail(H,\pk)\le\frac1R\sum_{i=1}^R\derr_{\pk,\sk_i}(H_i)+\frac\eps4.
\]
\end{claim}

\paragraph{Proof of \texorpdfstring{\cref{thm:pke}}{the theorem}.}
The query bound was shown above. Let $H$ be uniformly random and let $(\pk,\sk)\leftarrow\KeyGen^H$. Let $\ev{GOOD}$ be the complement of the event in~\eqref{eq:pke-keys}, which depends only on $H$ and has probability at least $1-\eps/4$. If $\ev{GOOD}$ occurs, then it applies to the keys $(\pk,\sk)$, and \cref{clm:challenge} gives
\[
  \fail(H,\pk)\le\derr_{\pk,\sk}(H)+\frac\eps4+\frac\eps4.
\]
The attack errs with probability $\E[\fail(H,\pk)]$. Bounding $\fail(H,\pk)$ by $1$ when $\ev{GOOD}$ does not occur and using $\E[\derr_{\pk,\sk}(H)]\le\gamma$, the attack errs with probability at most
\[
  \frac\eps4+\gamma+\frac\eps2<\gamma+\eps.
\]
Together with the query bound, this proves \cref{thm:pke}. It remains to prove \cref{clm:small,clm:challenge}.

\subsection{Proof of \texorpdfstring{\cref{clm:small}}{the Bound on the Threshold}}\label{sec:pke-small}

Fix $\pk,\sk\in\{0,1\}^\ell$ and $i\in[R]$, and condition on $D_{i-1}=d$, so that $H$ has distribution $U(d)$ by~\eqref{eq:pke-uniform}. We exhibit a pair of Step~2 with the key $\sk$ that passes at a threshold below $\derr_{\pk,\sk}(H)+\eps/4$. Its database consists of the values that the simulator reads from $H$.

Let $S$ be the simulator from~\eqref{eq:pke-sim} for $E_{\pk,\sk}$ and $d$ with accuracy $\eps'=\eps/10$ and failure probability $\eta$. It makes at most $W$ queries. For a function $G$ consistent with $d$, let $\rho(G)$ be the database of the inputs that $S$ queries on $G$ together with their values, so that $|\rho(G)|\le W$ and $\Domain(\rho(G))\cap\Domain(d)=\emptyset$, and let
\[
  \beta(G)=\Pr_{G'\leftarrow U(d\cup\rho(G))}\big[\,|S^G-\derr_{\pk,\sk}(G')|\ge\eps/10\,\big].
\]
Since $S$ is deterministic and queries only inputs outside $\Domain(d)$, for every database $\rho$ in the range of $\rho(\cdot)$, the functions $G$ consistent with $d$ that satisfy $\rho(G)=\rho$ are exactly the functions consistent with $d\cup\rho$, and $S$ has the same output on all of them. Consequently, conditioned on $\rho(G)=\rho$, the function $G\leftarrow U(d)$ has distribution $U(d\cup\rho)$, and therefore, by~\eqref{eq:pke-sim},
\[
  \E_{G\leftarrow U(d)}\big[\beta(G)\big]=\Pr_{G\leftarrow U(d)}\big[\,|S^G-\derr_{\pk,\sk}(G)|\ge\eps/10\,\big]\le\eta.
\]
Over $H\leftarrow U(d)$, consider the events
\[
  \ev{BAD}_1=\big\{\,|S^H-\derr_{\pk,\sk}(H)|\ge\eps/10\,\big\},\qquad\ev{BAD}_2=\big\{\beta(H)>t\big\}.
\]
By~\eqref{eq:pke-sim}, we have $\Pr[\ev{BAD}_1]\le\eta$, and by Markov's inequality and the last display, $\Pr[\ev{BAD}_2]\le\eta/t$.

Suppose that neither event occurs, and write $\rho^\star=\rho(H)$. Since $\beta(H)\le t$, the decryption error of $\sk$ exceeds $S^H+\eps/10$ on at most a $t$ fraction of the functions consistent with $d\cup\rho^\star$, so $\sk$ passes at threshold $S^H+\eps/10$ given $d\cup\rho^\star$. Since $\ev{BAD}_1$ does not occur, this gives
\[
  \bnd_{\pk,\sk}(d\cup\rho^\star)\le S^H+\frac\eps{10}<\derr_{\pk,\sk}(H)+\frac\eps4.
\]
The pair $(\sk,\rho^\star)$ is among the pairs of Step~2 in iteration $i$, since $|\rho^\star|\le W$ and $\Domain(\rho^\star)\cap\Domain(d)=\emptyset$, and Step~2 selects a pair with the smallest threshold. Hence $s_i\le\bnd_{\pk,\sk}(d\cup\rho^\star)<\derr_{\pk,\sk}(H)+\eps/4$. Therefore, the event in the claim requires $\ev{BAD}_1$ or $\ev{BAD}_2$, which has conditional probability at most $\eta+\eta/t=t^2+t\le2t$. Averaging over $d$ proves \cref{clm:small}.

\subsection{Proof of \texorpdfstring{\cref{clm:challenge}}{the Bound for the Challenge Ciphertext}}\label{sec:pke-challenge}

Fix a function $H$ and a public key $\pk$. For $b\in\{0,1\}$ and an input $z$, let $w^b_z$ be the query weight on $z$ of $\Enc^H(\pk,b)$. Thus, $\sum_zw^b_z\le q$. For $i\in[R]$, let $\cA_{i,b}$ be the quantum algorithm with oracle $G$ that computes $c\leftarrow\Enc^G(\pk,b)$ and outputs $1$ if $\Dec^{H_i}(\sk_i,c)\ne b$, where $H_i$ is fixed in its description. It queries its oracle only during encryption, so it makes at most $q$ queries and has query weight $w^b_z$ on $z$ when $G=H$. By~\eqref{eq:pke-fail}, $\fail(H,\pk)$ is the average of $f_{\cA_{i,b}}(H)$ over $i\in[R]$ and $b\in\{0,1\}$, and the average of $f_{\cA_{i,b}}(H_i)$ over $b$ is $\derr_{\pk,\sk_i}(H_i)$. Since $H$ and $H_i$ differ only on inputs in $\Domain(\rho_i)$, \cref{lem:hybrid} gives
\[
  f_{\cA_{i,b}}(H)\le f_{\cA_{i,b}}(H_i)+2\sqrt{q\cdot\sum_{z\in\Domain(\rho_i)}w^b_z}.
\]
By concavity of the square root, the disjointness of the sets $\Domain(\rho_i)$, and $\sum_zw^b_z\le q$,
\[
  \frac1R\sum_{i=1}^R2\sqrt{q\cdot\sum_{z\in\Domain(\rho_i)}w^b_z}\le2\sqrt{\frac qR\sum_{i=1}^R\sum_{z\in\Domain(\rho_i)}w^b_z}\le\frac{2q}{\sqrt R}\le\frac\eps4,
\]
where the last step uses $R\ge100q^2/\eps^2$. Averaging the previous inequality over $i$ and $b$ proves \cref{clm:challenge}.

\section{Complexity Classes Relative to Random Oracles}\label{sec:complexity}

In this section, we use the quantum simulator $\QSim$ of \cref{thm:main} to compare quantum and classical complexity classes relative to a uniformly random oracle $H:\{0,1\}^*\to\{0,1\}$ and a fixed oracle $O:\{0,1\}^*\to\{0,1\}$. We write $\mathsf{C}^{H,O}$ for a class $\mathsf{C}$ relative to both oracles, and we define these classes in \cref{sec:classes}. Two choices of $O$ are of particular interest.
\begin{itemize}
\item The empty oracle $O=\emptyset$, which answers $0$ on every query, gives the classes relative to $H$ alone.
\item A $\mathsf{PSPACE}$-complete language $O$ satisfies $\mathsf{PromiseBPP}^O=\mathsf{PromiseBQP}^O$ unconditionally.\footnote{For such $O$, the acceptance probability of a quantum oracle machine with oracle $O$ can be computed in polynomial space, so $\mathsf{PromiseBQP}^O=\mathsf{PromiseP}^O$.}
\end{itemize}

\paragraph{Decision problems.}
Our first result shows that $H$ collapses $\mathsf{PromiseBQP}$ to $\mathsf{PromiseP}$ exactly when $O$ alone collapses $\mathsf{PromiseBQP}$ to $\mathsf{PromiseBPP}$.

\begin{theorem}[Quantum decision problems]\label{thm:decision}
For every oracle $O$,
\[
  \Pr_H\big[\mathsf{PromiseP}^{H,O}=\mathsf{PromiseBQP}^{H,O}\big]=
  \begin{cases}
    1&\text{if }\mathsf{PromiseBPP}^O=\mathsf{PromiseBQP}^O,\\
    0&\text{otherwise.}
  \end{cases}
\]
The same holds with $\mathsf{PromiseBPP}^{H,O}$ in place of $\mathsf{PromiseP}^{H,O}$.
\end{theorem}

For $O=\emptyset$, \cref{thm:decision} gives
\[
  \Pr_H\big[\mathsf{PromiseP}^H=\mathsf{PromiseBQP}^H\big]=1\iff\mathsf{PromiseBPP}=\mathsf{PromiseBQP},
\]
and the probability is $0$ otherwise. Thus, for promise problems, the question of Fortnow and Rogers~\cite{FR99} whether $\mathsf{BPP}\neq\mathsf{BQP}$ relative to a random oracle is equivalent to the unrelativized question.

Blanc et al.~\cite[Theorem~2]{BDST26} proved this equivalence, with $\mathsf{PromiseBPP}^H$ in place of $\mathsf{PromiseP}^H$, assuming their exponential heavy-variable conjecture, which \cref{lem:heavy} implies (\cref{rem:bdst}). Before our work, their results and the proof of the Aaronson--Ambainis conjecture~\cite{Tur26} only gave a heuristic simulation~\cite[Theorem~11]{BDST26},
\[
  \mathsf{PromiseBPP}=\mathsf{PromiseBQP}\implies\Pr_H\big[\mathsf{PromiseBQP}^H\subseteq\mathsf{PromiseHeurBPP}^H\big]=1.
\]
In other words, every quantum algorithm then has a classical simulation that errs on an inverse-polynomial fraction of the inputs of each length.

\paragraph{Search problems.}
Our second result shows that, even when $\mathsf{PromiseP}^{H,O}=\mathsf{PromiseBQP}^{H,O}$, quantum algorithms solve a search problem that classical algorithms cannot solve, although its solutions can be verified classically. The search problem is due to Yamakawa and Zhandry~\cite{YZ24}.

\begin{theorem}[Verifiable search]\label{thm:search}
For every oracle $O$ with $\mathsf{PromiseBPP}^O=\mathsf{PromiseBQP}^O$,
\[
  \Pr_H\big[\mathsf{PromiseP}^{H,O}=\mathsf{PromiseBQP}^{H,O}\ \text{ and }\ \mathsf{TFNP}^{H,O}\cap\mathsf{FBQP}^{H,O}\not\subseteq\mathsf{FBPP}^{H,O}\big]=1.
\]
\end{theorem}

An oracle relative to which $\mathsf{P}=\mathsf{BQP}$ and $\mathsf{TFNP}\cap\mathsf{FBQP}\not\subseteq\mathsf{FBPP}$ follows easily by combining the oracle of Fortnow and Rogers~\cite{FR99} with this search problem. However, \cref{thm:search} is stronger, since it collapses $\mathsf{PromiseBQP}$, and not only $\mathsf{BQP}$, to deterministic polynomial time.

\paragraph{Classical witnesses.}
Our third result shows that quantum verifiers offer no advantage over classical verifiers for classical witnesses at any level of the quantum-classical polynomial hierarchy $\mathsf{QCPH}$~\cite{GSSSY18}.

\begin{theorem}[Classical witnesses]\label{thm:witness}
For every oracle $O$ with $\mathsf{PromiseBPP}^O=\mathsf{PromiseBQP}^O$,
\[
  \Pr_H\big[\mathsf{PromiseQC}\Sigma_d^{H,O}=\mathsf{Promise}\Sigma_d^{H,O}\text{ for every }d\ge1\big]=1.
\]
In particular, $\mathsf{PromiseQCMA}^{H,O}=\mathsf{PromiseNP}^{H,O}$ and $\mathsf{QCPH}^{H,O}=\mathsf{PH}^{H,O}$ with probability $1$ over $H$.
\end{theorem}

This result needs a classical simulation that is correct on every input. Indeed, the witnesses may depend on $H$, so they may lie among the few inputs on which a heuristic simulation errs.

\subsection{Classes}\label{sec:classes}

We now define the classes relative to $H$ and $O$. All oracle machines run in time polynomial in the length $n=|x|$ of their input $x$.
\begin{itemize}
\item A deterministic or probabilistic oracle machine obtains $H(y)$ or $O(y)$ in one step.
\item A quantum oracle machine with running time $t(n)$ is a deterministic polynomial-time machine that, on input $x$, outputs a quantum circuit $C_x$ with at most $t(n)$ qubits and at most $t(n)$ gates. Each gate is a Hadamard gate, a Toffoli gate, or one of the oracle gates $\ket{y,b}\mapsto\ket{y,b\oplus H(y)}$ and $\ket{y,b}\mapsto\ket{y,b\oplus O(y)}$.\footnote{These gates are universal for quantum computation~\cite{Shi03}.} The output of the machine is the result of measuring the output qubits of $C_x$ after running $C_x$ on $\ket{0\cdots0}$.
\end{itemize}

\paragraph{Decision problems.}
A promise problem $\Pi$ consists of disjoint sets $\Pi_{\mathrm{yes}}$ and $\Pi_{\mathrm{no}}$ of strings, and a language is a promise problem with $\Pi_{\mathrm{yes}}\cup\Pi_{\mathrm{no}}=\{0,1\}^*$. Let $Q_j=\exists$ for odd $j$ and $Q_j=\forall$ for even $j$.
\begin{description}
\item[$\mathsf{PromiseBQP}^{H,O}$] contains $\Pi$ if some quantum oracle machine $\cM$ satisfies
\[
  x\in\Pi_{\mathrm{yes}}\implies\Pr[\cM^{H,O}(x)=1]\ge2/3,\qquad x\in\Pi_{\mathrm{no}}\implies\Pr[\cM^{H,O}(x)=1]\le1/3.
\]
\item[$\mathsf{PromiseBPP}^{H,O}$ and $\mathsf{PromiseP}^{H,O}$] are defined in the same way with probabilistic and deterministic machines.
\item[$\mathsf{PromiseQC}\Sigma_d^{H,O}$] for $d\ge1$ contains $\Pi$ if there are a polynomial $p$ and a quantum oracle machine $\cV$ such that, with $w_1,\dots,w_d$ ranging over $\{0,1\}^{p(n)}$,
\begin{align*}
  x\in\Pi_{\mathrm{yes}}&\implies Q_1w_1\cdots Q_dw_d\ \big[\Pr[\cV^{H,O}(x,w_1,\dots,w_d)=1]\ge2/3\big],\\
  x\in\Pi_{\mathrm{no}}&\implies \neg\,Q_1w_1\cdots Q_dw_d\ \big[\Pr[\cV^{H,O}(x,w_1,\dots,w_d)=1]>1/3\big].
\end{align*}
\item[$\mathsf{Promise}\Sigma_d^{H,O}$] is defined in the same way with a deterministic machine $\cV$.
\end{description}
In particular, $\mathsf{PromiseQCMA}^{H,O}=\mathsf{PromiseQC}\Sigma_1^{H,O}$ and $\mathsf{PromiseNP}^{H,O}=\mathsf{Promise}\Sigma_1^{H,O}$. Dropping the prefix $\mathsf{Promise}$ gives the corresponding classes of languages, and
\[
  \mathsf{QCPH}^{H,O}=\bigcup_{d\ge1}\mathsf{QC}\Sigma_d^{H,O},\qquad\mathsf{PH}^{H,O}=\bigcup_{d\ge1}\Sigma_d^{H,O}.
\]

\paragraph{Search problems.}
A relation $R$ is a set of pairs of strings, and $y$ is a solution for $x$ if $(x,y)\in R$.
\begin{description}
\item[$\mathsf{FBQP}^{H,O}$] contains $R$ if some quantum oracle machine outputs a solution for every input with probability at least $2/3$.
\item[$\mathsf{FBPP}^{H,O}$] is defined in the same way with probabilistic machines.
\item[$\mathsf{TFNP}^{H,O}$] contains $R$ if every input $x$ has a solution, all solutions for $x$ have length at most $p(n)$ for a polynomial $p$, and a deterministic polynomial-time oracle machine decides whether $(x,y)\in R$.
\end{description}

\paragraph{Two facts.}
We use the following two facts throughout.
\begin{enumerate}[label=(F\arabic*)]
\item\label{fact:countable} There are countably many machines, so a statement that holds with probability $1$ over $H$ for each machine holds with probability $1$ for all machines simultaneously.
\item\label{fact:finite} A machine that errs on only finitely many inputs can be corrected by storing the correct outputs for these inputs.
\end{enumerate}

\subsection{Quantum Decision Problems}\label{sec:decision}

We prove \cref{thm:decision} in three steps.
\begin{enumerate}
\item \emph{Derandomization} (\cref{lem:derand}). A random oracle lets deterministic machines replace probabilistic ones.
\item \emph{Classical simulation} (\cref{lem:bqp-sim}). If $\mathsf{PromiseBPP}^O=\mathsf{PromiseBQP}^O$, then $\QSim$ can be made classical.
\item \emph{Lifting} (\cref{lem:lift}). A promise problem outside $\mathsf{PromiseBPP}^O$ stays outside $\mathsf{PromiseBPP}^{H,O}$.
\end{enumerate}
In the proofs of \cref{lem:derand,lem:bqp-sim}, we fix a machine $\cM$, and for each $H$, we let
\[
  Y^H=\big\{x:\Pr[\cM^{H,O}(x)=1]\ge2/3\big\},\qquad N^H=\big\{x:\Pr[\cM^{H,O}(x)=1]\le1/3\big\}.
\]
Every promise problem $\Pi$ that $\cM$ decides relative to $H$ and $O$ satisfies $\Pi_{\mathrm{yes}}\subseteq Y^H$ and $\Pi_{\mathrm{no}}\subseteq N^H$. We say that a machine \emph{errs} on $x$ if it rejects $x\in Y^H$ or accepts $x\in N^H$.

\paragraph{Derandomization.}
Bennett and Gill~\cite{BG81} proved the following for languages, and their proof also works for promise problems.

\begin{lemma}\label{lem:derand}
For every oracle $O$, $\Pr_H\big[\mathsf{PromiseBPP}^{H,O}=\mathsf{PromiseP}^{H,O}\big]=1$.
\end{lemma}

\begin{proof}
Let $\cM$ be a probabilistic oracle machine. By~\ref{fact:countable} and~\ref{fact:finite}, it suffices to construct a deterministic oracle machine $\cB'$ such that
\[
  \Pr_H\big[\cB'\text{ errs on only finitely many inputs}\big]=1.
\]
\begin{itemize}
\item \emph{Error reduction.} Let $\cB$ output the majority of $36n$ independent runs of $\cM$, and let $t(n)$ be its running time. For every $H$ and every $x\in Y^H\cup N^H$, the machine $\cB$ errs on $x$ with probability at most $2^{-2n}$.
\item \emph{Derandomization.} Let $\cB'$ run $\cB$ with its $j$-th random bit replaced by
\[
  r_j(x)=H\big(x\,b_j\,1^{t(n)}\big),
\]
where $b_j$ is the binary representation of $j$ with $\lceil\log_2(t(n)+1)\rceil$ bits. These strings are longer than $t(n)$, so $\cB$ and $\cM$ never query them on inputs of length $n$. Hence, the bits $r_j(x)$ are uniform and independent of the values of $H$ that $\cB$ queries and that determine whether $x\in Y^H\cup N^H$. Consequently, $\Pr_H[\cB'\text{ errs on }x]\le2^{-2n}$.
\item \emph{Borel--Cantelli.} By a union bound over the inputs of length $n$,
\[
  \sum_{n\ge1}\Pr_H\big[\exists x\in\{0,1\}^n:\ \cB'\text{ errs on }x\big]\le\sum_{n\ge1}2^n\cdot2^{-2n}<\infty.
\]
Hence, by the Borel--Cantelli lemma, $\cB'$ errs on only finitely many inputs with probability $1$ over $H$.
\end{itemize}
Since $\mathsf{PromiseP}^{H,O}\subseteq\mathsf{PromiseBPP}^{H,O}$ for every $H$, this proves the lemma.
\end{proof}

\paragraph{Classical simulation.}
The quantum steps of $\QSim$ only estimate expected query weights and the expected acceptance probability over simulated inputs. These estimates are promise problems in $\mathsf{PromiseBQP}^O$, and hence in $\mathsf{PromiseBPP}^O$ by assumption. To find the addresses with large expected query weight, we use branch and prune, following Blanc et al.~\cite{BDST26}.

\begin{lemma}\label{lem:bqp-sim}
For every oracle $O$ with $\mathsf{PromiseBPP}^O=\mathsf{PromiseBQP}^O$,
\[
  \Pr_H\big[\mathsf{PromiseBQP}^{H,O}\subseteq\mathsf{PromiseBPP}^{H,O}\big]=1.
\]
\end{lemma}

\begin{proof}
Let $\cM$ be a quantum oracle machine with running time $t(n)\ge n$. By~\ref{fact:countable} and~\ref{fact:finite}, it suffices to construct a probabilistic oracle machine $\cS$ such that, with probability $1$ over $H$,
\[
  \Pr_r\big[\cS\text{ errs on }x\big]<1/3\quad\text{for all but finitely many inputs }x,
\]
where $r$ is the internal randomness of $\cS$.

\emph{The simulated algorithm.} Fix an input $x$ of length $n\ge1$, let $t=t(n)$, and let $I$ be the set of strings of length less than $t$.\footnote{We identify these strings with strings of length $t$ by mapping $y$ to $0^{t-1-|y|}1y$.} The circuit $C_x$ queries $H$ only on $I$, and its queries to $O$ act as fixed unitaries. Hence, $C_x$ is a quantum algorithm that makes at most $t$ queries to the input $H_I\in\{0,1\}^I$, the restriction of $H$ to $I$, and
\[
  x\in Y^H\iff f_{C_x}(H_I)\ge2/3,\qquad x\in N^H\iff f_{C_x}(H_I)\le1/3.
\]
We simulate $C_x$ with $\QSim$ for $q=t$, $\eps=1/6$, and $\delta=2^{-2n}$, and we let $h$ and $K$ be its threshold and query cutoff.

\emph{Two promise problems.} For a database $d$ and a string $w$ of length at most $t$, let
\[
  \alpha_w(d)=\sum_{\substack{i\in I\setminus\Domain(d)\\ w\text{ is a prefix of }i}}a_{C_x,i}(d),
\]
and define the promise problems $\Pi_1$ and $\Pi_2$ by
\begin{align*}
  \Pi_{1,\mathrm{yes}}&=\big\{(x,d,w):\alpha_w(d)\ge h\big\}, & \Pi_{1,\mathrm{no}}&=\big\{(x,d,w):\alpha_w(d)\le h/2\big\},\\
  \Pi_{2,\mathrm{yes}}&=\big\{(x,d):\mu_{C_x}(d)\ge7/12\big\}, & \Pi_{2,\mathrm{no}}&=\big\{(x,d):\mu_{C_x}(d)\le5/12\big\}.
\end{align*}
Both problems are in $\mathsf{PromiseBQP}^O$. Indeed, by the identity for the expectation of $\hat p_i$ in \cref{sec:quantum}, the following procedure accepts with probability $\alpha_w(d)/t$.
\begin{algbox}{$P^O(x,d,w)$}
\item Sample $y\leftarrow U_{2t}(d)$ and $s\leftarrow[t]$.
\item Run $C_x$ on $y$ until just before its $s$-th query, and measure the query register to obtain $i$.
\item Accept if $C_x$ makes at least $s$ queries, $i\notin\Domain(d)$, and $w$ is a prefix of $i$.
\end{algbox}
It queries $O$ but not $H$, it runs in polynomial time, and the gap $h/(2t)$ between the two cases is inverse polynomial in $n$. Similarly, running $C_x$ on $y\leftarrow U_{2t}(d)$ accepts with probability $\mu_{C_x}(d)$. By assumption, $\Pi_1,\Pi_2\in\mathsf{PromiseBPP}^O$. Hence, by repetition, probabilistic machines $\cB_1$ and $\cB_2$ with oracle $O$ decide $\Pi_1$ and $\Pi_2$ with error at most $2^{-p(n)}$, for a polynomial $p$ that we choose below.

\emph{The classical simulator.} The machine $\cS$ is $\QSim$ with Steps~2 to~4 replaced by branch and prune and by $\cB_2$.
\begin{algbox}{$\cS^{H,O}(x)$}
\item Set $D=\emptyset$.
\item Let $W_0$ contain only the empty string. For $l=1,\dots,t$, let $W_l$ be the set of strings $wb$ with $w\in W_{l-1}$ and $b\in\{0,1\}$ such that $\cB_1$ accepts $(x,D,wb)$. If $|W_l|>2t/h$, set $\cC=\emptyset$ and go to Step~4.
\item Set $\cC=W_t$.
\item If $\cC=\emptyset$, output $\cB_2(x,D)$ and halt.
\item If $|D|=K$, output $0$ and halt.
\item Let $i$ be the smallest element of $\cC$. Query $H(i)$, add $(i,H(i))$ to $D$, and return to Step~2.
\end{algbox}

\emph{Analysis.} The analysis of $\QSim$ in \cref{sec:quantum} uses Steps~2 to~4 only through the following two properties, with fresh randomness in each step.
\begin{enumerate}[label=(P\arabic*)]
\item\label{prop:sel} \Cref{clm:selection} holds for the set $\cC$ computed in Steps~2 and~3.
\item\label{prop:est} Except with probability $\delta/8$, Step~4 outputs $1$ if $(x,D)\in\Pi_{2,\mathrm{yes}}$ and $0$ if $(x,D)\in\Pi_{2,\mathrm{no}}$.
\end{enumerate}
Property~\ref{prop:est} holds once $2^{-p(n)}\le\delta/8$. For~\ref{prop:sel}, fix $D=d$, and suppose that $\cB_1$ answers correctly on every instance of $\Pi_1$ that it receives. Then every string in $W_l$ satisfies $\alpha_w(d)>h/2$. For every length $l\in[t]$,
\[
  \sum_{|w|=l}\alpha_w(d)\le\sum_{i\in I}a_{C_x,i}(d)\le t\implies\big|\{w:|w|=l,\ \alpha_w(d)>h/2\}\big|<2t/h,
\]
so Step~2 never sets $\cC=\emptyset$. Moreover, for every $i\in I\setminus\Domain(d)$,
\[
  a_{C_x,i}(d)>h\implies\alpha_w(d)>h\text{ for every prefix }w\text{ of }i\implies i\in W_t.
\]
Hence, every $i\in\cC$ satisfies $a_{C_x,i}(d)>h/2$, and $\cC$ contains every $i\in I\setminus\Domain(d)$ with $a_{C_x,i}(d)>h$. Step~2 asks $\cB_1$ at most $4t^2/h$ questions, so all answers are correct except with probability $(4t^2/h)\cdot2^{-p(n)}$, which is at most $\zeta$ for a suitable polynomial $p$. This proves~\ref{prop:sel}.

\emph{Conclusion.} By~\ref{prop:sel},~\ref{prop:est}, and the analysis of $\QSim$, the following holds with probability at least $1-\delta$ over $H$ and $r$. The machine $\cS$ reaches Step~4 with a database $d$ such that $|f_{C_x}(H_I)-\mu_{C_x}(d)|<\eps/2=1/12$, and Step~4 answers correctly. In this case,
\[
  x\in Y^H\implies\mu_{C_x}(d)>7/12\implies\cS\text{ accepts},\qquad x\in N^H\implies\mu_{C_x}(d)<5/12\implies\cS\text{ rejects}.
\]
Hence, $\Pr_{H,r}[\cS\text{ errs on }x]\le2^{-2n}$. By Markov's inequality and a union bound,
\[
  \Pr_H\Big[\exists x\in\{0,1\}^n:\ \Pr_r[\cS\text{ errs on }x]\ge1/3\Big]\le2^n\cdot3\cdot2^{-2n}=3\cdot2^{-n},
\]
which is summable over $n$. Since $\cS$ runs in polynomial time, the Borel--Cantelli lemma completes the proof.
\end{proof}

\paragraph{Lifting.}
A promise problem outside $\mathsf{PromiseBPP}^O$ stays outside $\mathsf{PromiseBPP}^{H,O}$ with probability $1$ over $H$. This follows from a standard argument~\cite{BG81}.

\begin{lemma}\label{lem:lift}
For every oracle $O$ and every promise problem $\Pi\notin\mathsf{PromiseBPP}^O$,
\[
  \Pr_H\big[\Pi\in\mathsf{PromiseBPP}^{H,O}\big]=0.
\]
\end{lemma}

\begin{proof}
Suppose otherwise. By~\ref{fact:countable}, some probabilistic machine $\cM$ decides $\Pi$ relative to $H$ and $O$ for every $H$ in a set $S$ of positive probability. By the Lebesgue density theorem, there is an assignment $\sigma$ of values to finitely many strings such that
\[
  \Pr_H\big[H\in S\ \big|\ H\text{ agrees with }\sigma\big]\ge11/12.
\]
Let $\cB$ be the probabilistic machine with oracle $O$ that runs $\cM$ and answers each query to $H$ as follows.
\begin{itemize}
\item If $\sigma$ assigns the queried string, answer according to $\sigma$.
\item Otherwise, answer with a fresh uniform bit, and reuse this bit for repeated queries.
\end{itemize}
Then, for every $x\in\Pi_{\mathrm{yes}}\cup\Pi_{\mathrm{no}}$,
\[
  \Pr\big[\cB\text{ answers incorrectly on }x\big]\le\Pr_H\big[H\notin S\ \big|\ H\text{ agrees with }\sigma\big]+\frac13\le\frac1{12}+\frac13=\frac5{12}.
\]
Repetition reduces this error below $1/3$, so $\Pi\in\mathsf{PromiseBPP}^O$, which is a contradiction.
\end{proof}

\begin{proof}[Proof of \cref{thm:decision}]
We consider two cases.
\begin{itemize}
\item If $\mathsf{PromiseBPP}^O=\mathsf{PromiseBQP}^O$, then \cref{lem:bqp-sim,lem:derand} give, with probability $1$ over $H$,
\[
  \mathsf{PromiseBQP}^{H,O}\subseteq\mathsf{PromiseBPP}^{H,O}=\mathsf{PromiseP}^{H,O}\subseteq\mathsf{PromiseBQP}^{H,O}.
\]
\item Otherwise, some $\Pi\in\mathsf{PromiseBQP}^O$ is not in $\mathsf{PromiseBPP}^O$. Then $\Pi\in\mathsf{PromiseBQP}^{H,O}$ for every $H$, and $\Pi\notin\mathsf{PromiseBPP}^{H,O}$ with probability $1$ over $H$ by \cref{lem:lift}. Hence, with probability $1$ over $H$,
\[
  \mathsf{PromiseP}^{H,O}\subseteq\mathsf{PromiseBPP}^{H,O}\subsetneq\mathsf{PromiseBQP}^{H,O}.\qedhere
\]
\end{itemize}
\end{proof}

\subsection{Verifiable Search}\label{sec:search}

We now prove \cref{thm:search}. The first part is \cref{thm:decision}, and the second part uses the search problem of Yamakawa and Zhandry~\cite{YZ24}.

\begin{proof}[Proof of \cref{thm:search}]
We read the random oracle of Yamakawa and Zhandry with security parameter $n$ from the values of $H$ on the strings that begin with a fixed prefix encoding $n$. These oracles are uniform and independent for different $n$, and their result gives a relation $R^H$ on the inputs $1^n$ with the following three properties.
\begin{enumerate}[label=(\alph*)]
\item\label{yz:verify} Whether $(1^n,y)\in R^H$ can be decided by a deterministic polynomial-time machine with oracle $H$, and every solution for $1^n$ has length polynomial in $n$.
\item\label{yz:quantum} A quantum polynomial-time machine $\mathcal{Q}$ with oracle $H$ outputs a solution for $1^n$ with probability $1-\mathrm{negl}(n)$ over $H$ and its randomness.
\item\label{yz:classical} Every classical algorithm that makes polynomially many queries to $H$, with unbounded computation, outputs a solution for $1^n$ with probability $\mathrm{negl}(n)$ over $H$ and its randomness.
\end{enumerate}

\emph{Totality and quantum solvability.} By~\ref{yz:quantum} and Markov's inequality,
\[
  \Pr_H\Big[\Pr\big[\mathcal{Q}\text{ fails on }1^n\big]>1/3\Big]\le\mathrm{negl}(n).
\]
These probabilities are summable, so by the Borel--Cantelli lemma, with probability $1$ over $H$, the event inside happens for only finitely many $n$. For these $n$ and for the inputs that are not of the form $1^n$, we let the empty string be a solution. The resulting relation, which we still denote by $R^H$, satisfies the following.
\begin{itemize}
\item $R^H\in\mathsf{TFNP}^{H,O}$ by~\ref{yz:verify}, since the verifier can store the finitely many modified inputs.
\item $R^H\in\mathsf{FBQP}^{H,O}$, since $\mathcal{Q}$ can output the empty string on the modified inputs.
\end{itemize}

\emph{Classical hardness.} Let $\cB$ be a probabilistic polynomial-time machine with oracles $H$ and $O$. Since $O$ does not depend on $H$, an algorithm with unbounded computation can answer the queries to $O$ itself. Thus, $\cB$ is a classical algorithm that makes polynomially many queries to $H$, and by~\ref{yz:classical},
\[
  s_n=\Pr\big[\cB\text{ outputs a solution for }1^n\big]=\mathrm{negl}(n),
\]
where the probability is over $H$ and the randomness of $\cB$. By Markov's inequality,
\[
  \Pr_H\Big[\Pr\big[\cB\text{ outputs a solution for }1^n\big]\ge2/3\Big]\le3s_n/2.
\]
By the Borel--Cantelli lemma, with probability $1$ over $H$, the event inside happens for only finitely many $n$, so $\cB$ does not solve $R^H$. Hence, by~\ref{fact:countable}, $R^H\notin\mathsf{FBPP}^{H,O}$ with probability $1$ over $H$.
\end{proof}

\subsection{Classical Witnesses}\label{sec:witness}

We derive \cref{thm:witness} from \cref{thm:decision} by treating the witnesses as part of the input.

\begin{proof}[Proof of \cref{thm:witness}]
Fix $H$ such that $\mathsf{PromiseP}^{H,O}=\mathsf{PromiseBQP}^{H,O}$, which holds with probability $1$ by \cref{thm:decision}. Let $d\ge1$, and let $\Pi\in\mathsf{PromiseQC}\Sigma_d^{H,O}$ with a polynomial $p$ and a quantum oracle machine $\cV$. We write $\vec w=(w_1,\dots,w_d)$ with $w_1,\dots,w_d\in\{0,1\}^{p(|x|)}$, and we define the promise problem $\Pi'$ by
\[
  \Pi'_{\mathrm{yes}}=\big\{(x,\vec w):\Pr[\cV^{H,O}(x,\vec w)=1]\ge2/3\big\},\qquad\Pi'_{\mathrm{no}}=\big\{(x,\vec w):\Pr[\cV^{H,O}(x,\vec w)=1]\le1/3\big\}.
\]
Then $\Pi'\in\mathsf{PromiseBQP}^{H,O}=\mathsf{PromiseP}^{H,O}$, so some deterministic oracle machine $\cV'$ decides $\Pi'$. In other words, for every $(x,\vec w)$,
\[
  \Pr[\cV^{H,O}(x,\vec w)=1]\ge2/3\implies\cV'^{H,O}(x,\vec w)=1\implies\Pr[\cV^{H,O}(x,\vec w)=1]>1/3.
\]
Since the quantifiers $Q_1w_1\cdots Q_dw_d$ preserve implications, the definition of $\mathsf{PromiseQC}\Sigma_d^{H,O}$ gives
\begin{align*}
  x\in\Pi_{\mathrm{yes}}&\implies Q_1w_1\cdots Q_dw_d\ \big[\cV'^{H,O}(x,\vec w)=1\big],\\
  x\in\Pi_{\mathrm{no}}&\implies \neg\,Q_1w_1\cdots Q_dw_d\ \big[\cV'^{H,O}(x,\vec w)=1\big].
\end{align*}
Thus, $\Pi\in\mathsf{Promise}\Sigma_d^{H,O}$, and the other inclusion is clear. Restricting to languages gives $\mathsf{QCPH}^{H,O}=\mathsf{PH}^{H,O}$.
\end{proof}

\subsection{Quantum algorithms with oracle-dependent classical advice}\label{sec:advice}

Let $H\colon\cX\to\{0,1\}^n$ be a uniformly random function on a finite domain. A classical query reads the whole word at one address. Let $\cA^H(z)$ be a quantum algorithm that receives a classical string $z\in\{0,1\}^m$, makes at most $q$ queries to $H$, and outputs a bit. Write $p_z(H)=\Pr[\cA^H(z)=1]$. A challenger $\cZ$ may inspect the entire oracle before choosing $z$ and may use its own randomness. It passes only $z$ to $\cA$, so conditioning on $H$ and $z$ fixes the acceptance probability at $p_z(H)$.

\begin{theorem}[Classical simulation with oracle-dependent advice]\label{thm:lift}
For every $\eps,\delta\in(0,1)$, there is a randomized classical algorithm $\cB$ that receives the same input $z$, makes at most
\[
  O\big((qn+1)^{18}\eps^{-10}(m+1+\log(1/\delta))^{7/2}\big)
\]
classical queries to $H$ on every execution, and satisfies
\[
  \Pr_H\!\left[\ \forall z\in\{0,1\}^m:\ 
  \big|\Pr[\cB^H(z)=1]-p_z(H)\big|\le\eps\ \right]\ge 1-\delta.
\]
Consequently, for every challenger $\cZ$,
\[
  \left|\Pr[\cB^H(\cZ^H)=1]-\Pr[\cA^H(\cZ^H)=1]\right|\le\eps+\delta.
\]
Here each probability includes the choice of $H$ and the randomness of the algorithms.
\end{theorem}

\begin{proof}
View the table of $H$ as $n|\cX|$ independent uniform bits. A quantum query that XORs $H(u)$ into an answer register can be implemented by querying its $n$ component bits into the corresponding answer qubits. Thus $\cA$ makes at most $qn$ bit queries. Apply the deterministic simulator of \cref{cor:inputs} with parameters $\eps/2$ and $\delta/2$ (padding to one query if needed). Its estimate $T_z(H)$ is within $\eps/2$ of $p_z(H)$ for every $z$ simultaneously, except on a set of oracles of probability at most $\delta/2$. Each classical bit query costs at most one word query. Truncate the estimate to $[0,1]$, round it to a probability within $\eps/2$, and output $1$ with that probability. This gives the first claim.

Fix an oracle in the good set. Whichever string $\cZ$ chooses, the two acceptance probabilities differ by at most $\eps$. On the remaining oracles they differ by at most $1$. Averaging over the challenger and the oracle proves the second claim.
\end{proof}

To recover the usual advice setting, take $z=(x,a_H)$, where $a_H$ is chosen before the ordinary input $x$ is known. For every oracle in the good set, the simulator can use the same $a_H$ on every $x$ of the prescribed length. The query bound uses $m=|x|+|a_H|$. This is where the logarithmic dependence on the failure fraction matters. In \cref{cor:inputs}, assigning failure probability $\delta/2^m$ to each fixed $z$ adds only $m\log 2$ to $\log(1/\delta)$. A query bound polynomial in the inverse failure fraction would instead incur an exponential dependence on $m$. For a constant number of query rounds, the same application follows from Blanc et al.~\cite[Theorem~1]{BDST26}, since the component queries of each word query can be made in parallel.

\section*{Acknowledgments}
AC was supported in part by a Carnegie Mellon University CyLab Presidential Fellowship and in part by the following grants of Vipul Goyal: NSF award 1916939, the DARPA SIEVE program, a gift from Ripple, a U.S. Department of Energy NETL award, a J.P. Morgan Faculty Fellowship, a PNC Center for Financial Services Innovation Award, and a Carnegie Mellon University CyLab seed funding award.

DK and KT were supported in part by AFOSR, NSF
CNS-2247727 and a Google Research Scholar award. This material is based upon work
supported by the Air Force Office of Scientific Research under award numbers FA9550-23-1-0543 and FA9550-26-1-B338. 

\bibliographystyle{alpha}
\bibliography{refs}

\end{document}